\documentclass[sigplan,10pt]{acmart}

\copyrightyear{2026}\acmYear{2026}
\setcopyright{cc}
\setcctype{by}
\acmConference[SIGOPS ATC 2026]{The 2026 ACM SIGOPS Annual Technical Conference}{November 15-18, 2026}{Hong Kong, China}
\acmBooktitle{The 2026 ACM SIGOPS Annual Technical Conference (SIGOPS ATC 2026), November 15-18, 2026, Hong Kong, China}
\acmDOI{10.1145/3828523.3857032}
\acmISBN{979-8-4007-2818-1/2026/11}

\usepackage{algorithm}
\usepackage{algorithmic}
\usepackage{subcaption}
\usepackage{textcomp}

\usepackage{enumitem}
\usepackage{multirow}

\usepackage{siunitx}  %
\usepackage{makecell}

\newcommand{\PaperName}{\textsc{TensorBridge}}

\AtBeginDocument{%
  }
\begin{document}

\title{TensorBridge: Bridging Microscaled FP4 Weights to FP8 Tensor Cores for LLM Serving}

\author{Jiaxiang Zou}
\affiliation{%
  \institution{The Hong Kong University of Science and Technology (Guangzhou)}
  \city{Guangzhou}
  \country{China}
}
\email{jzou521@connect.hkust-gz.edu.cn}

\author{Yonghao Chen}
\affiliation{%
  \institution{The Hong Kong University of Science and Technology (Guangzhou)}
  \city{Guangzhou}
  \country{China}
}
\email{ychen433@connect.hkust-gz.edu.cn}

\author{Rui Meng}
\affiliation{%
  \institution{The Hong Kong University of Science and Technology (Guangzhou)}
  \city{Guangzhou}
  \country{China}
}
\email{rmeng603@connect.hkust-gz.edu.cn}

\author{Ruilong Wu}
\affiliation{%
  \institution{The Hong Kong University of Science and Technology (Guangzhou)}
  \city{Guangzhou}
  \country{China}
}
\email{rwu408@connect.hkust-gz.edu.cn}

\author{Xinyu Chen}
\authornote{Corresponding author.}
\affiliation{%
  \institution{The Hong Kong University of Science and Technology (Guangzhou)}
  \city{Guangzhou}
  \country{China}
}
\email{xinyuchen@hkust-gz.edu.cn}

\begin{abstract}

Low-bit LLM serving increasingly targets W4A8 execution, where 4-bit weights reduce memory traffic while 8-bit activations retain a high-throughput Tensor Core path. NVFP4 is an attractive checkpoint format for this regime because its E2M1 payloads and group-16 E4M3 scales preserve accuracy better than coarse integer W4 formats. However, deployed GPUs without native NVFP4 Tensor Core support cannot execute these checkpoints as stored. Keeping these checkpoints on such GPUs falls back to A16 execution and misses the FP8 Tensor Core path. Converting them offline to FP8 or integer W4A8 recovers that path, but either doubles weight traffic or gives up NVFP4's accuracy advantage.
This paper presents \PaperName{}, a software-defined NVFP4A8 execution path for native NVFP4 checkpoints on Hopper GPUs. \PaperName{} treats NVFP4-to-FP8 translation as register-level WGMMA operand construction rather than checkpoint conversion or expanded-weight materialization. Because Hopper's CUDA cores lack FP8 multipliers, it exploits floating-point multiplication approximation
(FPMA) to turn E2M1-by-E4M3 scaling into CUDA-core integer shift-and-add operations. These CUDA-core operations construct FP8-compatible operands directly in registers, so Tensor Cores stay dedicated to FP8 WGMMA.
\PaperName{} reaches 71.98\% average zero-shot accuracy, only 0.28 points below BF16 and 0.59 points above W4A8. It outperforms vLLM CUTLASS W4A8 by 1.15$\times$ and NVFP4A16 Marlin by 2.62$\times$ geometric mean. 
\PaperName{} is open-sourced at \url{https://github.com/CLab-HKUST-GZ/atc26-tensorbridge}.
\end{abstract}



\maketitle

\section{Introduction}

Large language models (LLMs) are increasingly central to production AI services, making checkpoint-to-hardware mapping critical for efficient serving.
NVFP4~\cite{abecassis2025pretraining} is becoming a practical FP4-era deployment format, 
with native training support and public checkpoints entering the Hugging Face~\cite{wolf2019huggingface}, TensorRT-LLM~\cite{nvidia_trtllm}, and vLLM~\cite{kwon2023efficient} ecosystems.
This shift is reinforced by native NVFP4 support in Blackwell and Rubin GPU architectures~\cite{nvidia_nvfp4_inference_blog, nvidia_rubin_platform}.
Together, NVFP4 is emerging as a key checkpoint target for next-generation LLM serving, combining high 4-bit accuracy with compact weight storage and bandwidth efficiency.
With an NVFP4A8 execution path on Hopper, the same NVFP4 checkpoint can be served by Blackwell's native NVFP4 Tensor Cores and by Hopper's FP8 Tensor Cores, so operators no longer need hardware-specific weight artifacts.

Among serving-oriented quantization schemes, W4A8 is an attractive deployment point because 4-bit weights reduce traffic while 8-bit activations retain an 8-bit Tensor Core path~\cite{hu2025liquidgemm,lin2025qserve,zhang2024qqq}.
Adjacent precision points give up one side of this tradeoff. W8A8 doubles weight traffic~\cite{dettmers2022gpt3, kuzmin2022fp8, micikevicius2022fp8, xiao2023smoothquant}, and W4A16 keeps activations on a wider path~\cite{frantar2022gptq,lin2024awq,frantar2025marlin}. W4A4 goes the other way and makes activation accuracy fragile~\cite{zhao2024atom, ashkboos2024quarot, liu2024spinquant}.
NVFP4 strengthens this W4A8 point by improving accuracy over coarse integer W4, using E2M1 payloads and group-16 E4M3 scales to preserve local weight ranges more faithfully.
NVFP4A8 is also distinct from the native NVFP4 W4A4 mode on Blackwell: it consumes the same NVFP4 weights but keeps FP8 activations, trading 4-bit activation throughput for activation accuracy, and it is the operating point that Hopper's FP8 Tensor Cores can serve.

However, this accuracy-oriented, high-throughput checkpoint choice does not carry directly to Hopper-class GPUs~\cite{nvidia_h100_architecture_whitepaper}, 
including H100 and H200, which remain a major production inference platform~\cite{nvidia_h100_datasheet,nvidia_h200_datasheet}.
Although Hopper provides high-throughput FP8-class Tensor Core execution, its warp-group matrix multiply-accumulate (WGMMA) interface cannot consume NVFP4 checkpoints as stored~\cite{nvidia_hopper_tuning_guide}: 
it expects FP8-class operands, while NVFP4 stores packed E2M1 payloads that must be combined with group-16 E4M3 scales before multiplication.
No existing Hopper path serves the native NVFP4 checkpoint with 4-bit weight traffic on the FP8-class Tensor Core path. We call this mismatch the storage-execution gap.

This mismatch leaves Hopper deployment with only compromised fallbacks. 
Keeping the native NVFP4 checkpoint leads to NVFP4A16 Marlin-style execution~\cite{frantar2025marlin}, preserving storage but missing the FP8-class Tensor Core path.
Rewriting the checkpoint into FP8 or integer W4A8 recovers a Hopper-friendly execution path, but either doubles weight traffic or sacrifices NVFP4's accuracy advantage.
Using NVFP4 checkpoints on NVFP4-capable GPUs and separate integer W4A8 artifacts on Hopper avoids the A16 fallback, but splits one model into hardware-specific weights. The extra copies add storage and cache pressure and complicate placement.

To address this deployment dilemma, this paper presents \textbf{\PaperName{}}, a software-defined NVFP4A8 execution path for native NVFP4 checkpoints on Hopper GPUs. The key insight is to move NVFP4-to-FP8 translation from checkpoint conversion and weight materialization into register-level WGMMA operand construction. This translation must run on CUDA cores in front of every WGMMA, and Hopper's CUDA cores have no FP8 multiplier. Scaling an E2M1 weight by its E4M3 group scale therefore requires converting both to BF16, multiplying, and converting the product back to FP8. Each CUDA-core thread does provide a 32-bit integer adder. Floating-point multiplication approximation (FPMA)~\cite{zou2025axcore} makes this adder sufficient: for normal floating-point values, multiplication can be approximated by integer addition of the encodings with an exponent-bias correction. Because NVFP4 stores each weight as an E2M1 nibble and each group scale as an E4M3 byte, \PaperName{} applies the scale directly to packed weight codes with integer masks, shifts, and byte-wise additions, so a single 32-bit addition produces four FP8 operands without any floating-point multiply. This lightweight conversion is interleaved with asynchronous WGMMA, so most of its cost hides behind Tensor Core execution.
FPMA supplies the arithmetic identity; our contribution is the end-to-end design that makes it deployable: scale prefolding against FP8 overflow, subnormal conversion and zero-marker masking for E2M1 corner cases, and a WGMMA operand mapping and pipeline that keep converted weights in registers and off the critical path.
Our contributions are as follows:
\begin{itemize}[leftmargin=*]
\item We formulate NVFP4A8 execution on Hopper as a storage-execution gap between NVFP4 checkpoints and Hopper's WGMMA interface, which has no native FP4 operand.
\item We introduce an FPMA register bridge that constructs FP8-compatible WGMMA fragments directly from the packed E2M1 payloads and group-16 E4M3 scales of an unchanged NVFP4 checkpoint without BF16/FP16 materialization. Load-time recoding prevents FP8 overflow and handles E2M1 zero and subnormal codes. Normal payloads stay within one E4M3 ULP.
\item We co-design a Hopper WGMMA mainloop and serving backend around the bridge. The mainloop moves weights and scales in packed form into registers and overlaps their conversion with WGMMA so that it stays off the critical path. A workload-aware backend keeps SMs busy across serving shapes.

\item Experimental results show that \PaperName{} reaches 71.98\% average zero-shot accuracy, only 0.28 points below BF16, while improving over W4A8 by 0.59 points; 
at the same time, it outperforms vLLM CUTLASS W4A8 by 1.15$\times$ and NVFP4A16 Marlin by 2.62$\times$ geometric mean.
Integrated into vLLM, \PaperName{} improves offline serving throughput by 1.13$\times$ over W4A8 and 1.35$\times$ over NVFP4A16 Marlin, while retaining the NVFP4 accuracy.
\end{itemize}

\begin{figure}[t]
    \centering
    \includegraphics[width=\columnwidth]{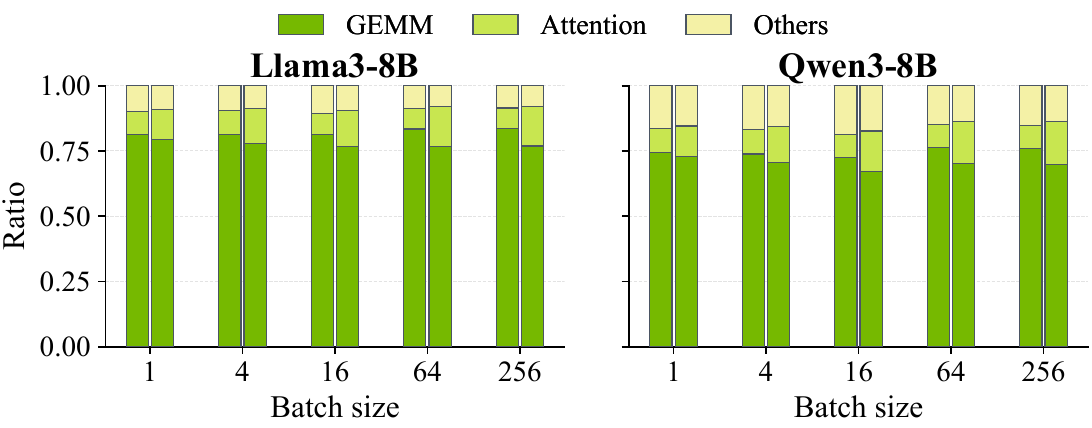}
    \caption{Time breakdown of decode phase inference for prefix input length 128 (left bar) and 1024 (right bar).}
    \Description{Two panels of stacked bar charts, for Llama3-8B and Qwen3-8B, showing the fraction of decode time spent in GEMM, attention, and other operators at batch sizes 1, 4, 16, 64, and 256, with one bar per prefix length (128 and 1024). GEMM takes about 70 to 85 percent of the time in every configuration.}
    \label{fig:gemm_latency_breakdown}
\end{figure}

\section{Background}
\label{sec:background}

\subsection{LLM Serving and Low-Bit GEMM Execution}

\textbf{GEMM-Dominated Serving.}
Autoregressive LLM serving alternates between prefill, which processes prompt tokens in parallel, and decode, which produces one token per active request.
Serving runtimes optimize batching, scheduling, memory management, and KV-cache movement around this loop~\cite{yu2022orca,kwon2023efficient,zheng2024sglang,qin2025mooncake,yuan2024llm}.
GEMM remains the dominant compute component: Figure~\ref{fig:gemm_latency_breakdown} decomposes decode-phase inference time measured in vLLM~\cite{kwon2023efficient} into GEMM, attention, and other runtime components, and the dense projection and feed-forward GEMMs account for more than 70\% of inference time across batch sizes and prefix lengths.

\begin{figure}[t]
    \centering

    \begin{subfigure}[t]{0.56\columnwidth}
        \centering
        \includegraphics[width=\linewidth]{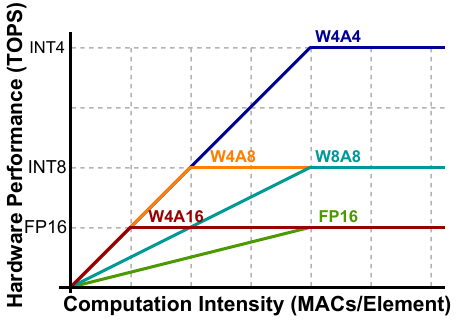}
        \caption{Roofline Model}
        \label{fig:roofline-model}
    \end{subfigure}
    \begin{subfigure}[t]{0.42\columnwidth}
        \centering
        \includegraphics[width=\linewidth]{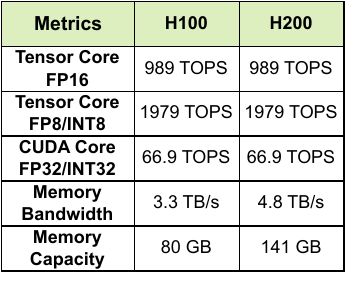}
        \caption{Hardware Metrics}
        \label{fig:hardware-metrics}
    \end{subfigure}

    \caption{LLM-serving GEMM roofline and key performance metrics of NVIDIA H100/H200 GPUs.}
    \Description{Top: a roofline plot of hardware throughput versus computation intensity, with FP16, INT8, and INT4 ceilings and lines for W4A16, W4A8, W8A8, FP16, and W4A4; W4A8 reaches the INT8 ceiling at a lower intensity than W8A8. Bottom: a table comparing H100 and H200: 989 TOPS FP16 Tensor Core, 1979 TOPS FP8 and INT8 Tensor Core, 66.9 TOPS CUDA core, 3.3 versus 4.8 TB/s memory bandwidth, and 80 versus 141 GB memory.}
    \label{fig:key-performance}
\end{figure}

\textbf{The W4A8 Roofline Position.}
Low-bit GEMM performance is often summarized by a roofline view: narrower operands reduce data movement and expose higher Tensor Core throughput.
W8A8 and FP8 GEMM reach fast 8-bit Tensor Cores but move twice as many weight bits as 4-bit storage~\cite{dettmers2022gpt3, kuzmin2022fp8, micikevicius2022fp8, xiao2023smoothquant};
W4A16 keeps weights compact but remains tied to a higher-precision compute path;
and W4A4 narrows activations further but makes activation accuracy much harder to preserve.
W4A8 combines 4-bit weight traffic with an 8-bit activation path~\cite{hu2025liquidgemm,lin2025qserve}, improving its roofline position under the H100/H200 throughput and bandwidth tiers shown in Figure~\ref{fig:roofline-model} and Figure~\ref{fig:hardware-metrics}.

\textbf{Kernel Constraints.}
In deployment, however, a stored low-bit format that is not directly consumable by matrix multiply-accumulate (MMA) instructions must be translated into MMA-ready fragments before Tensor Core issue.
QServe~\cite{lin2025qserve} reduces dequantization overhead, LiquidGEMM~\cite{hu2025liquidgemm} overlaps dequantization with loading and MMA, and MARLIN~\cite{frantar2025marlin} co-designs its weight layout and scheduling around dequantization.
Their common lesson is that a low-bit format realizes its roofline position only when this translation stays off the GEMM critical path.
These kernels build INT8 operands from integer W4 (QServe, LiquidGEMM) or FP16/BF16 fragments for A16 execution (MARLIN, Quant-LLM~\cite{xia2024quant}). None of them constructs FP8 operands from a floating-point payload and a floating-point block scale, which NVFP4A8 on Hopper requires.

\subsection{Quantization and the NVFP4 Format}

\textbf{Quantization Design Space.}
Quantization compresses high-precision tensor values into low-bit codes plus scale metadata, so codebook design and scaling granularity determine both numerical fidelity and kernel cost.
Post-training quantization (PTQ) methods show that W4 weights can preserve LLM quality through calibration, reconstruction, scaling transformations, and rotations~\cite{frantar2022gptq, lin2024awq, shao2023omniquant, ashkboos2024quarot, liu2024spinquant, hu2025ostquant}, but efficient W4 kernels often rely on W4A16 execution or coarse group-wise integer quantization, where one scale is amortized over many weights.
Floating-point and microscaling formats improve range tracking with exponent fields~\cite{micikevicius2022fp8,kuzmin2022fp8} and small-block shared scales~\cite{liu2023llm,zhang2024afpq,lee2025amxfp4}, but their efficiency depends on matching bit-width, granularity, and scale representation to the hardware execution path~\cite{egiazarian2025bridginggappromiseperformance,chen2025intvsfpcomprehensive}.

\textbf{NVFP4 Format.}
NVFP4~\cite{abecassis2025pretraining} realizes fine-grained scaling as a block-scaled FP4 format.
A normalized floating-point~\cite{ieee754} value is written as:
\begin{equation}
\label{eq:fp_normal}
x = (-1)^S \cdot 2^{E-B} \cdot (1+M),
\end{equation}
where $E$, $M$ and $B$ denote exponent, mantissa and bias, respectively.
NVFP4 stores each element as a signed E2M1 payload with unsigned magnitudes $\{$0, 0.5, 1.0, 1.5, 2.0, 3.0, 4.0, 6.0$\}$, where the $0$ and $0.5$ entries correspond to zero and subnormal encodings.
For each group $g$, 16 payloads share a positive FP8 E4M3 scale $s_{\mathrm{FP8}}$, and the tensor additionally carries an FP32 scale $s_{\mathrm{FP32}}$. 
If $q_{g,i}$ denotes the decoded E2M1 value of element $i$ in group $g$, the reconstructed weight is
\begin{equation}
\label{eq:nvfp4_decode}
\hat{w}_{g,i}
= s_{\mathrm{FP32}} \cdot s_{\mathrm{FP8}} \cdot q_{g,i},
\qquad 0 \le i < 16 .
\end{equation}
This group-16 floating-point scaling distinguishes NVFP4 from coarse integer W4 formats: scale metadata becomes part of the operand stream rather than a sparsely amortized side input.
An NVFP4 checkpoint thus fixes its payloads and both scale levels as part of the stored model. An execution path may approximate Equation~\eqref{eq:nvfp4_decode} with bounded error, but it must compute from these encodings rather than re-derive weights under a different codebook or scale granularity.

\textbf{From Numerical Format to Checkpoint Format.}
NVFP4 is also becoming a distribution format rather than only an internal numerical type: native NVFP4 training is supported in NVIDIA's Transformer Engine and demonstrated at pretraining scale~\cite{nvidia_te_nvfp4, abecassis2025pretraining, dong2026dissecting, panferov2026quartetii}, and NVFP4 models are exported as unified Hugging Face checkpoints~\cite{nvidia_modelopt} with public model cards~\cite{hf_nemotron3_super_nvfp4, hf_nemotron3_ultra_nvfp4, hf_qwen36_nvfp4, hf_deepseekv4_nvfp4, hf_gemma4_nvfp4} and deployment paths in TensorRT-LLM and vLLM~\cite{nvidia_trtllm, kwon2023efficient}.
On the hardware side, Blackwell-generation Tensor Cores execute NVFP4 natively and the announced Rubin generation continues this path~\cite{nvidia_blackwell_architecture}, making NVFP4 a cross-generation deployment target rather than a transitional format.
For a serving operator, an NVFP4 checkpoint is therefore an upstream artifact whose storage and numerical semantics are fixed before deployment, not a quantization configuration chosen by the serving stack.

\begin{figure}[t]
    \centering
    \includegraphics[width=\columnwidth]{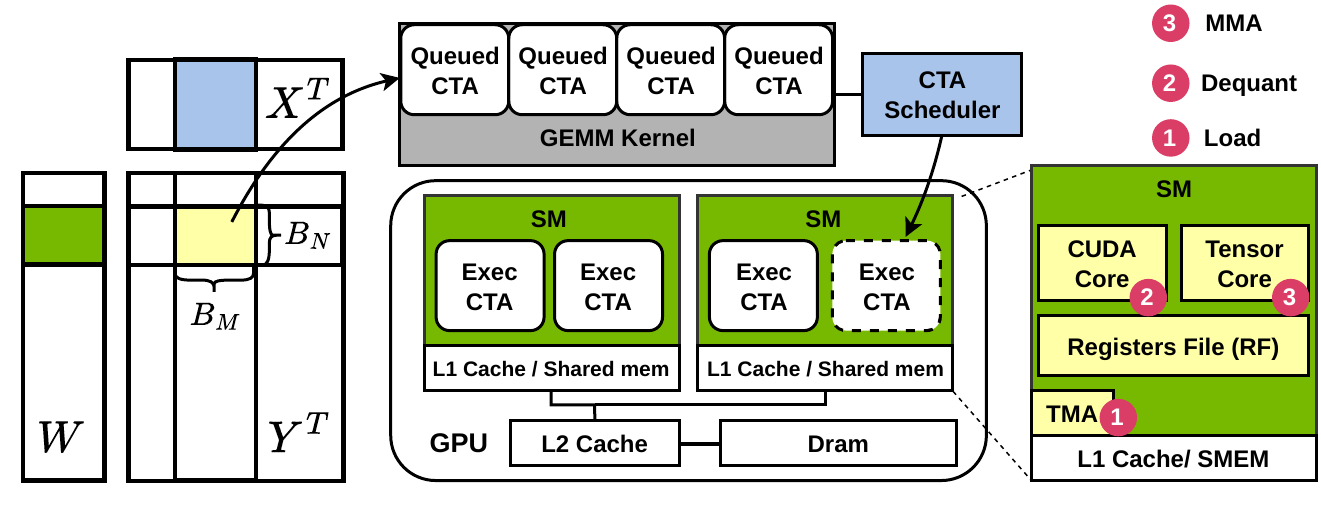}
    \caption{Hopper GPU execution model when performing W4A8 GEMM.}
    \Description{Diagram of a GEMM computed as Y transposed equals W times X transposed, tiled into BM by BN output tiles. The kernel queues CTAs, and a CTA scheduler dispatches them to SMs that share an L2 cache and DRAM. An enlarged SM shows three steps: TMA loads data into shared memory, CUDA cores dequantize, and Tensor Cores perform MMA.}
    \label{fig:GPU_execution_model}
\end{figure}

\subsection{Mixed-Precision GEMM on GPUs}

Figure~\ref{fig:GPU_execution_model} summarizes the execution hierarchy a mixed-precision GEMM kernel must fit.
The kernel tiles the output into $B_M\times B_N$ blocks; each tile becomes one cooperative thread array (CTA), which the CTA scheduler dispatches to a Streaming Multiprocessor (SM).
A resident CTA's warps share that SM's L1 cache and shared memory (SMEM) and reach global memory (GMEM) through the L2 cache, so this tile-to-CTA-to-SM mapping fixes how much data each SM stages on chip and where each weight tile must be converted before it can be multiplied.

This hierarchy separates how weights are stored from how the multiply executes.
W4A16 and W4A8 kernels keep weights in a compact 4-bit form to cut GMEM traffic, but the Tensor Core consumes a different operand, so each CTA must convert its packed weights in flight after they reach the SM.
The right inset of Figure~\ref{fig:GPU_execution_model} places these stages on Hopper: \emph{load} streams weight tiles through GMEM, L2, and SMEM via the Tensor Memory Accelerator (TMA); \emph{dequant} builds per-thread fragments in registers on the CUDA cores; and \emph{MMA} issues FP8-class WGMMA on the Tensor Cores.
Warp-specialized producer-consumer schedules overlap these stages, but overlap does not make dequantization free. It still spends CUDA-core cycles and register bandwidth on the critical path between data arrival and WGMMA issue.

\begin{figure}[t]
    \centering

    \begin{subfigure}{\columnwidth}
        \centering
        \includegraphics[width=\linewidth]{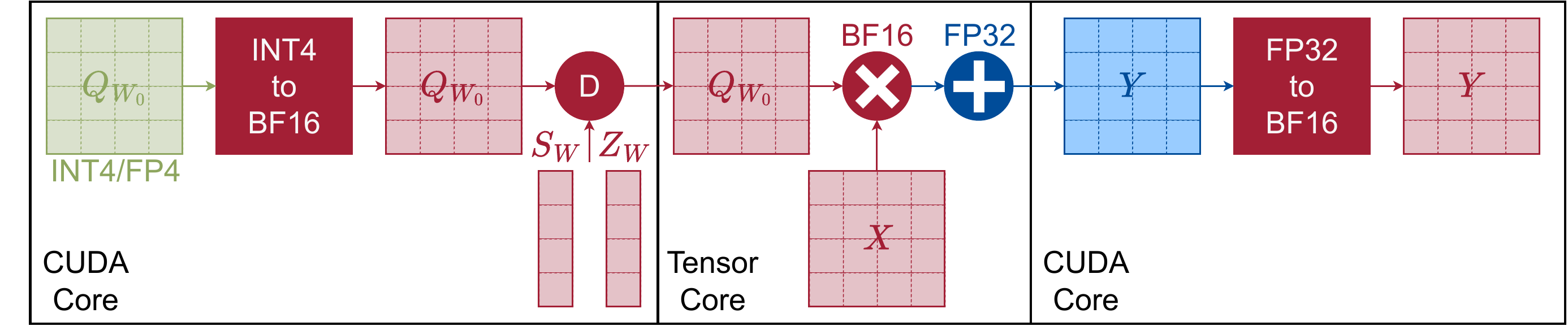}
        \caption{W4A16 Marlin.}
        \label{fig:nvfp4a8-background-marlin}
    \end{subfigure}

    \begin{subfigure}{\columnwidth}
        \centering
        \includegraphics[width=\linewidth]{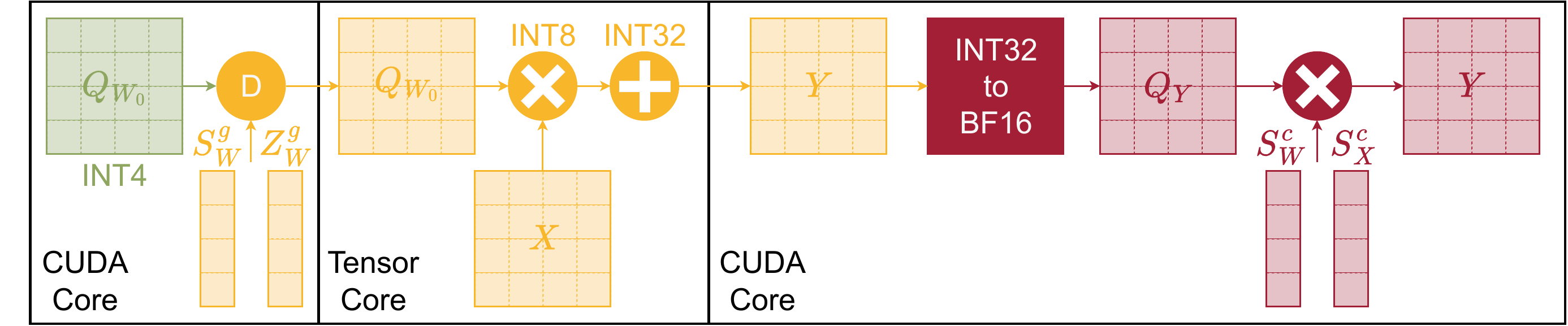}
        \caption{W4A8 LiquidGEMM.}
        \label{fig:nvfp4a8-background-liquid}
    \end{subfigure}

    \begin{subfigure}{\columnwidth}
        \centering
        \includegraphics[width=\linewidth]{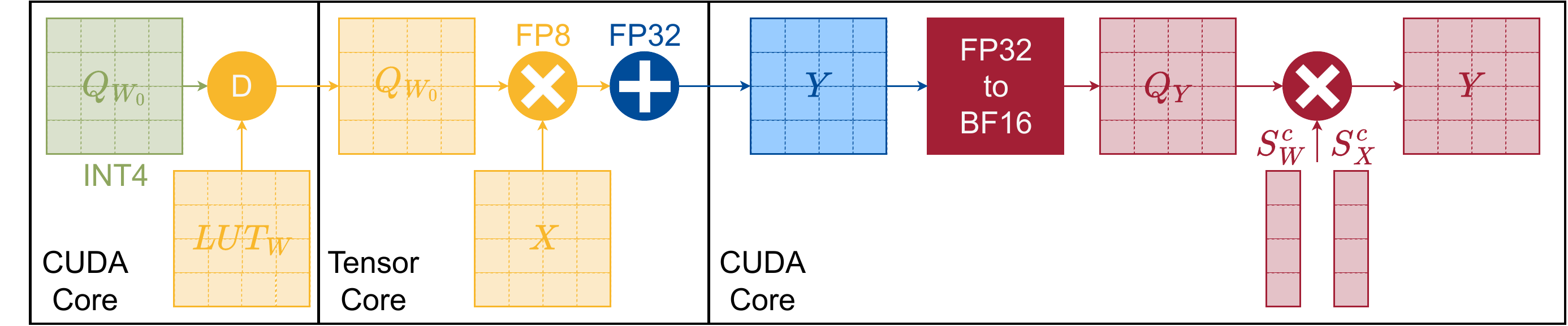}
        \caption{W4A8 CUTLASS.}
        \label{fig:nvfp4a8-background-cutlass}
    \end{subfigure}

    \caption{Background comparison of representative mixed-precision GEMM methods.}
    \Description{Three dataflow diagrams, each split into CUDA core, Tensor Core, and CUDA core stages. Marlin converts INT4 or FP4 weights to BF16, dequantizes them with scales and zero points, and multiplies in BF16 with FP32 accumulation. LiquidGEMM dequantizes INT4 to INT8 with group scales and zero points, multiplies in INT8 with INT32 accumulation, and rescales the output with per-channel scales. CUTLASS converts INT4 weights to FP8 through a lookup table, multiplies in FP8 with FP32 accumulation, and rescales the output.}
    \label{fig:nvfp4a8-background-compare}
\end{figure}

Figure~\ref{fig:nvfp4a8-background-compare} shows how representative kernels realize this three-stage path.
W4A16 Marlin (Figure~\ref{fig:nvfp4a8-background-marlin}) expands 4-bit weights to BF16 with a per-group scale and zero-point ($S_W, Z_W$) and runs a 16-bit multiply, preserving accuracy but doubling the operand width.
LiquidGEMM (Figure~\ref{fig:nvfp4a8-background-liquid}) dequantizes INT4 to INT8 with a group scale and zero-point, multiplies on the INT8 Tensor Core, and rescales the INT32 result with per-channel scales in the epilogue, while CUTLASS (Figure~\ref{fig:nvfp4a8-background-cutlass}) drives the FP8 Tensor Core but reconstructs each FP8 weight from INT4 through a lookup table ($LUT_W$).
In all three kernels, the weight conversion lands on the critical path ahead of MMA.

\section{Motivation}
\label{sec:motivation}

A Hopper-compatible NVFP4A8 path must satisfy three targets at once: W4-level weight traffic, FP8-class Tensor Core execution for A8 serving, and the fine-grained NVFP4 format of the checkpoint.

\subsection{Why Existing Hopper Paths Fail}

Although Blackwell-class GPUs execute NVFP4 natively~\cite{nvidia_blackwell_architecture}, installed Hopper fleets remain the workhorse for LLM inference, so NVFP4 checkpoints and pre-Blackwell hardware will coexist for the foreseeable future.
On Hopper, the storage-execution gap leaves operators three fallbacks, each lossy in system terms: keep the NVFP4 checkpoint and fall back to A16 execution, convert it offline to an FP8 artifact, or re-quantize it into an integer W4A8 artifact.

\textbf{Fallback 1: keeping the checkpoint degrades execution to A16.}
Weight-only kernels such as Quant-LLM and Marlin target W6A16 or W4A16~\cite{xia2024quant,frantar2025marlin}. They keep low-bit weights compact, but reconstruct BF16/FP16 fragments before multiplication. Applied to NVFP4, this route preserves checkpoint while moving the E2M1-by-E4M3 reconstruction off Hopper FP8 Tensor Core path. Thus, vLLM's available NVFP4 Marlin-style backend is NVFP4A16, not NVFP4A8.

\textbf{Fallback 2: offline FP8 conversion spends the W4 storage advantage.}
Offline conversion to FP8 restores Hopper's FP8 GEMM path, but turns the NVFP4 weight stream into an 8-bit artifact. This doubles weight traffic and removes the W4 bandwidth advantage in memory-bound regimes (Figure~\ref{fig:roofline-model}).
The expansion also costs capacity: 4.5-bit NVFP4 weights are about 44\% smaller than 8-bit FP8 weights, and the HBM they free can hold additional KV cache, which bounds the serving batch size.
The GPU fleet must then store and schedule a separate FP8 derivative alongside the native NVFP4 checkpoint.

\textbf{Fallback 3: integer W4A8 re-quantization gives up NVFP4's accuracy.}
QServe and LiquidGEMM target integer W4A8, not microscaled floating-point weights~\cite{lin2025qserve,hu2025liquidgemm}. Their fast path relies on integer affine reconstruction with coarse group scales, so reusing it for NVFP4 requires re-quantizing the checkpoint into INT4 weights. This discards the E2M1 codebook and group-16 E4M3 scales that give NVFP4 its accuracy advantage (Section~\ref{sec:Accuracy}).

\textbf{Lookup tables cost as much traffic as FP8 weights.}
One might keep NVFP4 and load, with every group, a precomputed table of its eight FP8 products (E2M1 magnitude $\times$ group scale), as CUTLASS mixed-dtype W4A8 kernels in vLLM and SGLang do~\cite{kwon2023efficient,zheng2024sglang}. Dequantization then becomes a table lookup, but the table travels with the weights. With group size 128, an eight-entry FP8 table adds only $(8\times8)/128=0.5$ bits per weight; with NVFP4's group-16 scaling, it adds $(8\times8)/16=4$ bits, so payload plus table reach $4+4=8$ bits per weight, as much as storing FP8 weights.

\subsection{Requirements for a Software-Defined Bridge}

This gap translates into four requirements for a software-defined, register-resident bridge from packed NVFP4 storage to FP8-compatible WGMMA fragments; each requirement protects a property that one of the fallbacks above gives up.

\textbf{Keep weights at 4 bits in memory.}
Packed E2M1 payloads and group-16 E4M3 scales (4.5 bits per weight) must be what HBM stores and what global and shared memory move; weights expand to 8 bits only in registers. This keeps the W4 bandwidth advantage for memory-bound decoding and the smaller model footprint, whose freed HBM holds more KV cache.

\textbf{Run on the FP8 Tensor Cores.}
Hopper's FP8 WGMMA delivers twice the BF16 Tensor Core throughput, and A8 serving already quantizes activations to FP8. The bridge must therefore feed FP8 weight operands from registers directly into WGMMA instead of falling back to 16-bit operands.

\textbf{Execute the NVFP4 checkpoint as distributed.}
NVFP4 is an accurate and widely adopted 4-bit format: its group-16 E4M3 scales preserve accuracy better than coarse integer W4, and NVFP4 checkpoints ship through Hugging Face, TensorRT-LLM, and vLLM. The bridge must compute from the checkpoint's E2M1 codes and scales without re-quantization, keep true zeros exact, and represent the E2M1 subnormal value.

\textbf{Keep conversion off the critical path.}
In a steady-state Hopper mainloop, the relevant latency is the interval between useful WGMMA instructions rather than the standalone instruction count of the conversion routine:
\begin{equation}
T_{\mathrm{iter}} \approx
\max\left(
T_{\mathrm{tma}},
T_{\mathrm{tc}},
T_{\mathrm{s2r}} + T_{\mathrm{bridge}}^{\mathrm{exposed}} +
T_{\mathrm{issue}} + T_{\mathrm{wait}}
\right).
\end{equation}
The bridge must therefore be scheduled with shared-to-register movement, WGMMA issue, and barrier waits so that most of its work is hidden behind Tensor Core execution and memory movement.

\subsection{Key Insight}

The key insight behind \PaperName{} is to build FP8 WGMMA operands in registers directly from the NVFP4 encodings.
This is possible because, apart from the per-tensor scale, dequantizing an NVFP4 weight is a product of two floating-point codes: its 4-bit E2M1 value and the 8-bit E4M3 scale of its group.
The obstacle is that Hopper performs FP8 multiplication only inside Tensor Cores; CUDA cores can convert FP8 values but cannot multiply them, so a conventional dequantizer widens both operands to BF16, multiplies, and narrows the result back to FP8.
Integer addition, in contrast, is available on every CUDA-core thread at 32-bit width, where one instruction updates four byte lanes at once.
Floating-point multiplication approximation (FPMA) explains why this product can be computed on the encodings themselves.
For a normal value $x = (-1)^S \cdot 2^{E-B} \cdot (1+M)$ (Equation~\eqref{eq:fp_normal}), FPMA approximates $\log_2(1+M) \approx M$, so the exponent and mantissa fields together form a fixed-point approximation of $\log_2|x|$.
Because logarithms turn products into sums, multiplication can be approximated by adding the encoded exponent-mantissa fields with bias correction:
\[
R = X + Y - B,
\]
where \(X\), \(Y\), and \(R\) denote the fixed-point interpretations of the source and result encodings.
The E2M1 and E4M3 layouts make this addition cheap: shifting an E2M1 magnitude left by two bits places its two exponent bits on the low E4M3 exponent bits and its mantissa bit on the top E4M3 mantissa bit, so after bias correction one byte addition of the shifted nibble and the scale byte yields the approximate E4M3 product.
Exponents add exactly; only the mantissa cross term is dropped.

The identity holds only in the normal domain of in-range values, which leads to three design implications.
First, the byte sum must stay within E4M3: a large scale times the largest E2M1 value, 6.0, exceeds the E4M3 range, so the scale range must be adjusted before the add.
Second, the add is unaware of true zero and of the E2M1 subnormal code, which must be handled separately.
Third, these repairs must stay off the WGMMA critical path rather than form a separate conversion stage; otherwise, the bridge would simply trade memory traffic for exposed CUDA-core latency.

\section{\PaperName{} Design}

\subsection{Overview}
\label{sec:design-overview}

\PaperName{} turns packed NVFP4 weights into a fused NVFP4A8 GEMM data path: weights and scales travel compactly to registers, become FP8-compatible WGMMA fragments there, and are never staged as expanded weights.
The design is a chain of five mechanisms, each resolving the problem the previous one leaves open.
(1)~The FPMA bridge (Section~\ref{sec:fpma-bridge}) constructs FP8 operands cheaply, but must prevent E4M3 overflow and repair the zero and subnormal codes that fall outside FPMA's normal-domain assumption.
(2)~The constructed operands live in registers, yet only one WGMMA operand can be sourced from registers; the WGMMA-oriented mapping (Section~\ref{sec:wgmma-tiling}) computes $Y^T=WX^T$ so that the weight fragment occupies that operand.
(3)~Even when fragments feed WGMMA directly, each issue would still wait for shared-to-register movement and bridge work; the overlap pipeline (Section~\ref{sec:overlap-pipeline}) prepares later fragments while earlier WGMMAs execute.
(4)~This pipeline needs fragments that arrive in WGMMA order without in-loop reordering; the preinterleaved layout (Section~\ref{sec:preint-layout}) fixes this order offline.
(5)~Once the per-CTA mainloop is efficient, small serving shapes can still leave SMs idle; the workload-aware backend (Section~\ref{sec:kernel-design}) chooses data-parallel or Stream-K scheduling accordingly.

\textbf{Execution contract.}
We distinguish three levels throughout the paper.
(i)~\emph{Checkpoint}: \PaperName{} loads the published NVFP4 checkpoint unchanged; it neither re-quantizes weights nor produces a second artifact.
(ii)~\emph{Execution encoding}: after loading, a one-pass recoding prefolds scale bytes and recodes and permutes packed nibbles in memory (Sections~\ref{sec:fpma-bridge} and~\ref{sec:preint-layout}). It keeps 4.5 bits per weight and writes nothing back.
(iii)~\emph{Numerics}: the bridge approximates Equation~\eqref{eq:nvfp4_decode}. Normal payloads stay within one E4M3 ULP, and true zeros stay exact. The subnormal 0.5 exceeds one ULP only with the four smallest scale codes. Groups whose scales are too small to prefold are flushed to zero; they are under 1\% of groups in every tested checkpoint.

\subsection{FPMA Dequantization}
\label{sec:fpma-bridge}

The FPMA bridge is responsible for reconstructing NVFP4 weights in the FP8 domain without materializing BF16 intermediates. In the reference path, each E2M1 weight and each E4M3 group scale are decoded to BF16, multiplied, and then rounded back to an E4M3-compatible byte before GEMM. This sequence follows Equation~\eqref{eq:nvfp4_decode} up to FP8 rounding, but it places conversion and scalar multiplication in the GEMM mainloop. \PaperName{} instead keeps the common case in registers and replaces the multiply with an encoding-domain FPMA update. Making this path practical requires three pieces: offline range prefolding to avoid E4M3 overflow, a bounded normal-domain FPMA approximation, and subnormal conversion and zero-marker masking for E2M1 corner cases.

\subsubsection{Overflow-Safe Scale Prefolding}

\begin{figure}[t]
    \centering
    \includegraphics[width=\columnwidth]{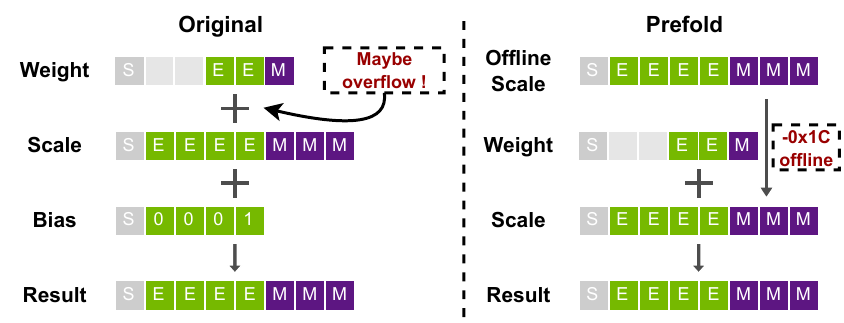}
    \caption{Offline preprocessing converts raw NVFP4 scale codes into the byte-domain required by the FPMA bridge. The bridge consumes prefolded scale bytes $\widetilde{s}_{\mathrm{FP8}}=s_{\mathrm{FP8}}-\texttt{0x1C}$; the numerical factor 6 is restored by the global FP32 scale, while the code-domain subtraction is part of the FPMA approximation.}
    \Description{Bit-field diagram with two halves. Original: the weight, the scale, and a bias of 0001 are added in the E4M3 bit layout, and adding the weight to the scale may overflow. Prefold: the scale is reduced by 0x1C offline, so at runtime only the weight and the prefolded scale are added to produce the result.}
    \label{fig:prefold}
\end{figure}

A valid E4M3 scale can be as large as 448 and the largest E2M1 magnitude is 6.0, so the local product $s_{\mathrm{FP8}}\cdot q_w$ can reach 2688, far beyond the E4M3 range; in the encoding domain, the byte sum would carry into the sign bit or the neighboring byte lane. \PaperName{} therefore lets the FP8 byte in registers represent the scaled-down product $s_{\mathrm{FP8}}\cdot q_w/6$, and restores the factor 6 exactly in the global scale, $s'_{\mathrm{FP32}}=6s_{\mathrm{FP32}}$.

The division by 6 is realized on scale codes. In E4M3, 1.0 is encoded as $\mathtt{0|0111|000}=\mathtt{0x38}$ and 6.0 as $\mathtt{0|1001|100}=\mathtt{0x4C}$, so subtracting $\mathtt{0x4C}-\mathtt{0x38}=\mathtt{0x14}$ from a scale code is the FPMA counterpart of dividing by 6. Unlike the numerical division, which the global scale compensates exactly, this code subtraction is itself an FPMA approximation because 6 is not a power of two; Section~\ref{sec:fpma-error} includes its error. A normal FPMA add also needs the identity-bias row in Figure~\ref{fig:prefold}, a $\mathtt{0001}$ offset in the E4M3 exponent position. As a full byte, this bias is $\mathtt{0b0\_0001\_000}=\mathtt{0x08}$, the E2M1 code of 1.0 ($\mathtt{0b0010}$) shifted left by two bits. Rather than subtracting both constants in the mainloop, \PaperName{} folds them into one offline offset:
\begin{equation}
\Delta =
\underbrace{(\mathtt{0x4C}-\mathtt{0x38})}_{\text{range prefold }=\mathtt{0x14}}
+
\underbrace{\mathtt{0b0\_0001\_000}}_{\text{FPMA identity bias }=\mathtt{0x08}}
= \mathtt{0x1C}.
\end{equation}
At runtime, the bridge only computes $\widetilde{s}_{\mathrm{FP8}}+(q_w\ll2)$ with $\widetilde{s}_{\mathrm{FP8}}=s_{\mathrm{FP8}}-\Delta$. An E2M1 value of 6.0 yields $s_{\mathrm{FP8}}-\mathtt{0x1C}+\mathtt{0x1C}=s_{\mathrm{FP8}}$, exactly $s_{\mathrm{FP8}}\cdot6/6$, while 1.0 yields $s_{\mathrm{FP8}}-\mathtt{0x14}$, the FPMA approximation of $s_{\mathrm{FP8}}/6$.

This byte-wise add is safe only for raw scale codes in $[\texttt{0x1C},\texttt{0x7E}]$. The lower bound keeps $s_{\mathrm{FP8}}-\Delta$ from underflowing. The upper bound is the code of 448, the largest finite E4M3 value, so every valid scale satisfies it. It also caps every result magnitude at \texttt{0x7E}, so the sum never carries into the sign bit or the next byte lane of a packed register.

At load time, \PaperName{} applies this preprocessing in one pass (Algorithm~\ref{alg:nvfp4_checkpoint_preprocess}): all-zero groups and below-bound scale codes ($s_{\mathrm{FP8}}<\texttt{0x1C}$) become structural zeros, the remaining scale bytes are prefolded, and the global scale becomes $s'_{\mathrm{FP32}}=6s_{\mathrm{FP32}}$. On an H100, preprocessing all 280 NVFP4 linear layers of the 10.5-GB Qwen3-14B checkpoint takes 0.50\,s, compared with 2.06\,s to load the checkpoint and copy it to the GPU.

\begin{algorithm}[t]
\caption{Lightweight NVFP4 checkpoint preprocessing for FPMA dequantization.}
\label{alg:nvfp4_checkpoint_preprocess}
\begin{algorithmic}[1]
\REQUIRE Existing NVFP4 checkpoint tensors: packed FP4 weights $Q$, raw E4M3 group-scale bytes $s_{\mathrm{FP8}}$, and global FP32 scale $s_{\mathrm{FP32}}$
\ENSURE Preprocessed packed FP4 weights $Q$, prefolded group-scale bytes $\widetilde{s}_{\mathrm{FP8}}$, and updated global scale $s'_{\mathrm{FP32}}$

\STATE $c_{\min} \gets \texttt{0x1C}$, $\Delta \gets \texttt{0x1C}$

\FOR{each FP4 group $g$}
    \STATE $z_g \gets \mathrm{AllZeroFP4Group}(Q_g)$
    \IF{$s_{\mathrm{FP8},g} = 0$ or $z_g$ or $s_{\mathrm{FP8},g} < c_{\min}$}
        \STATE $Q_g \gets 0$ \COMMENT{Map zero or underflowed groups to structural zero.}
        \STATE $\widetilde{s}_{\mathrm{FP8},g} \gets 0$
    \ELSE
        \STATE $\widetilde{s}_{\mathrm{FP8},g} \gets s_{\mathrm{FP8},g} - \Delta$ \COMMENT{Prefold the scale byte.}
    \ENDIF
\ENDFOR

\STATE $s'_{\mathrm{FP32}} \gets 6s_{\mathrm{FP32}}$
\RETURN $Q$, $\widetilde{s}_{\mathrm{FP8}}$, $s'_{\mathrm{FP32}}$
\end{algorithmic}
\end{algorithm}

The preprocessing itself loses precision only in groups whose scale codes fall below the safe lower bound and are therefore flushed to zero. Table~\ref{tab:prefold-underflow} shows that this affected fraction is below 1\% across the tested models. Official NVIDIA NVFP4 checkpoints behave the same: Gemma-4-31B~\cite{hf_gemma4_nvfp4} has no underflowed groups (0/1.30B), and Nemotron-3-120B~\cite{hf_nemotron3_super_nvfp4} only 0.115\% (8.10M/7.05B). These entries are attached to small scales, so flushing them behaves like a tiny amount of structured sparsity and has negligible impact on both MSE and perplexity in our ablations.

\begin{table}[t]
\centering
\caption{Underflow ratio introduced by offline scale prefolding. The affected fraction is below 1\% across all tested checkpoints.}
\label{tab:prefold-underflow}
\resizebox{\columnwidth}{!}{%
\begin{tabular}{@{}lr@{\hspace{0.6em}}|@{\hspace{0.6em}}lr@{}}
\toprule
Model & Underflow ratio & Model & Underflow ratio \\
\midrule
Llama-2-7B    & 0\%         & Qwen3-8B         & $7.47\times10^{-3}$\% \\
Llama-3-8B    & 0\%         & Qwen3-14B        & $5.81\times10^{-6}$\% \\
Llama-3.3-70B & 0.82\%      & Qwen3.6-35B-A3B  & 0.72\% \\
\midrule
Gemma-4-31B$^\dagger$ & 0\% & Nemotron-3-120B$^\dagger$ & 0.115\% \\
\bottomrule
\end{tabular}%
}
\end{table}

\subsubsection{Normal-Domain FPMA Error}
\label{sec:fpma-error}

\begin{figure}[t]
    \centering
    \includegraphics[width=\columnwidth]{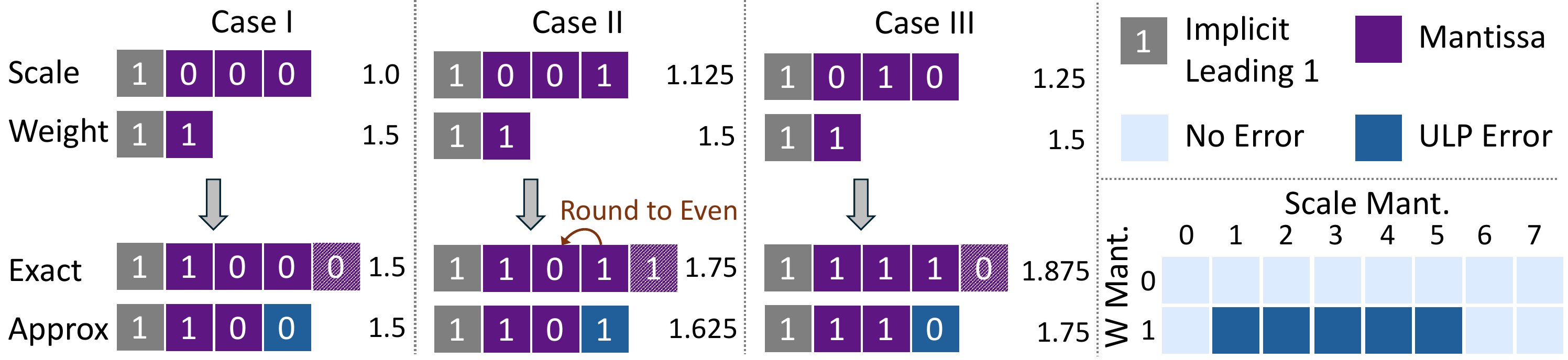}
    \caption{FPMA dequantization introduces only ULP-level error for normal E4M3-by-E2M1 inputs. A comparable part of the observed difference also appears in the exact-multiply baseline because the exact product must still be rounded back to FP8.}
    \Description{Three columns of bit-level examples showing scale and weight mantissas with the exact and approximate products. Case I: 1.0 times 1.5 is exact. Case II: 1.125 times 1.5 gives 1.75 after round-to-even, while FPMA gives 1.625. Case III: 1.25 times 1.5 gives exactly 1.875, while FPMA gives 1.75. A grid of weight mantissa 0 or 1 against scale mantissa 0 to 7 marks a one-ULP error only for weight mantissa 1 with scale mantissa 1 to 5.}
    \label{fig:FPMA-error}
\end{figure}

For normal values, FPMA reformulates the E4M3-by-E2M1 multiplication as an addition over floating-point encodings. The conventional path computes
\begin{equation}
    \mathrm{round}_{\mathrm{E4M3}}
    \left(\mathrm{BF16}(s_g) \times \mathrm{BF16}(q_w)\right),
\end{equation}
where $s_g$ is the E4M3 group scale and $q_w$ is the E2M1 payload. A native FP8 multiplier would shorten the arithmetic path, but its result would still be rounded into the destination E4M3 byte. The FPMA bridge instead computes the destination byte directly:
\begin{equation}
    \mathrm{E4M3}(s_g) +_{\mathrm{enc}}
    \left(\mathrm{E2M1}(q_w) \ll 2\right)
    \rightarrow \mathrm{E4M3\text{-}compatible~byte},
\end{equation}
where $+_{\mathrm{enc}}$ denotes byte-level addition over the encoded representation. The implementation realizes this operation with masks, shifts, byte-lane additions, and permutation instructions, so multiple packed FP4 payloads are converted per register before WGMMA consumes them.

The error source therefore changes from BF16-to-E4M3 rounding to the FPMA approximation itself. For normal E4M3-by-E2M1 inputs, exponent fields add exactly under $+_{\mathrm{enc}}$, so any deviation comes from the single E2M1 mantissa bit and the three E4M3 mantissa bits. Figure~\ref{fig:FPMA-error} (left) shows three cases. FPMA is exact when the mantissa cross term vanishes (Case~I). When the exact product is not representable, FPMA lands half a ULP from it, on the side opposite to round-to-even (Case~II). When the exact product is representable, FPMA lands one ULP low, which is the worst case (Case~III). Of the sixteen mantissa combinations (right), only five incur error: those with an E2M1 mantissa bit of 1 and a scale mantissa code from 1 to 5, each exactly one ULP from the round-to-nearest-even result. With prefolding, the bridge evaluates $s_{\mathrm{FP8}}\cdot(q_w/6)$ rather than $s_{\mathrm{FP8}}\cdot q_w$, which moves the mantissa factor 1.5 of the constant 6 into this analysis: payloads $\pm$1.5, $\pm$3.0, and $\pm$6.0 make $q_w/6$ a power of two and convert exactly, whereas $\pm$1.0, $\pm$2.0, and $\pm$4.0 take the one-ULP case. To check the end-to-end bound exhaustively, we enumerate all $16\times256=4096$ raw E2M1/E4M3 pairs against $\mathrm{round}_{\mathrm{E4M3}}(s_{\mathrm{FP8}}\cdot q_w/6)$: of the 1,584 pairs that reach FPMA after preprocessing, 1,092 match it exactly and 484 differ by one ULP; every normal E2M1 payload stays within one ULP, and all zero payloads are exact.

\subsubsection{E2M1 Subnormal Conversion and Zero-Marker Masking}
\label{sec:snc}

FPMA's encoding-domain approximation assumes normal operands. This matters little for E4M3, whose subnormal region is a small fraction of its code space. E2M1 has only two exponent bits, so zero and the subnormal 0.5 take one quarter of its non-sign codes. Neither can enter the byte add as is. Adding a nonzero scale byte to the zero code yields a nonzero FP8 byte. The shifted 0.5 code has its mantissa bit set under a zero exponent field, so the add reads it as a normal value with a spurious mantissa.

\PaperName{} resolves both codes offline through subnormal conversion (SNC), which recodes the packed nibbles once at load time. The subnormal 0.5 is stored as magnitude code \texttt{000}, exactly one exponent step below the code of 1.0 (\texttt{010}), so the unchanged FPMA add produces half of the 1.0 result. True zero takes the code \texttt{001} freed by this swap and becomes a zero marker; its sign is dropped. All other codes are unchanged. The sign bit passes through the add because sums never carry (Section~\ref{sec:fpma-bridge}). SNC therefore never runs in the mainloop: the runtime only recognizes zero markers and clears their outputs.

\begin{figure}[t]
    \centering
    \includegraphics[width=\columnwidth]{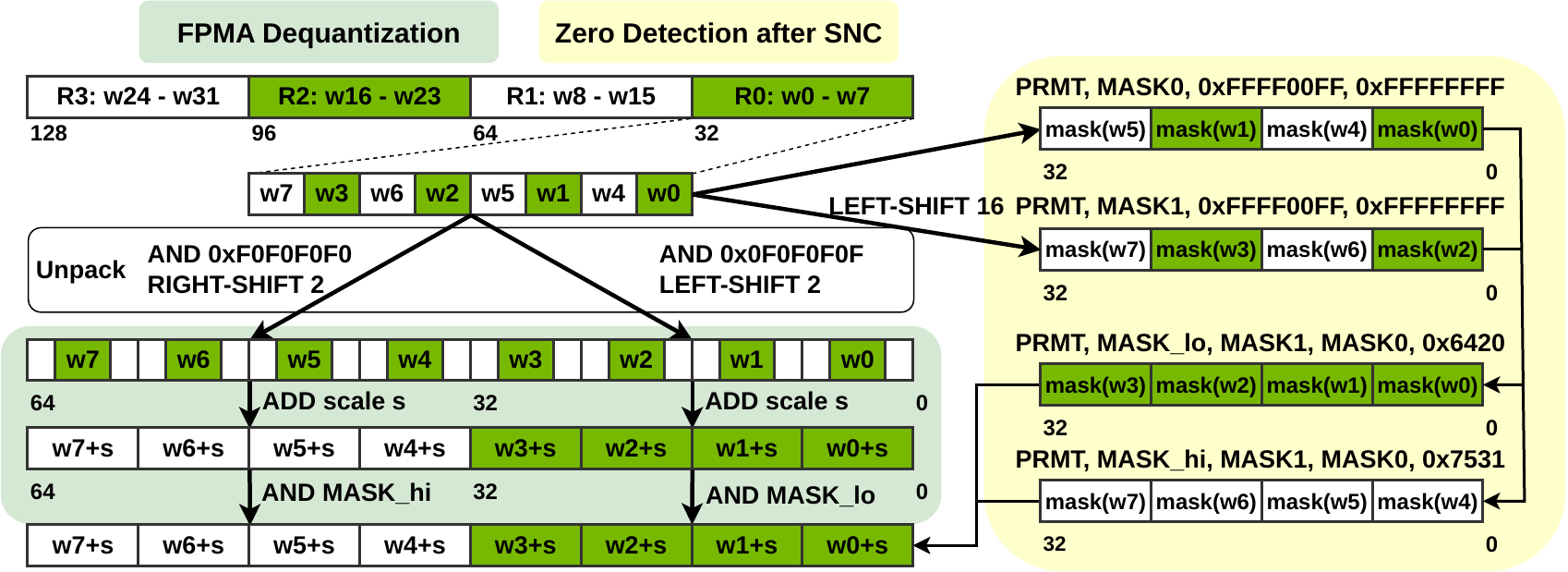}
    \caption{Packed FPMA dequantization with SNC-aware zero masking. FP4 lanes are converted to FP8-compatible bytes through byte-wise FPMA with prefolded scales, while \texttt{prmt} generates nonzero masks directly from the packed word so that true-zero lanes are cleared without per-lane branches.}
    \Description{Register-level diagram. A 128-bit load holds weights w0 to w31 in four 32-bit registers. One register of eight FP4 weights is unpacked by AND masks and 2-bit shifts into two 32-bit words of byte lanes, the scale is added to every lane, and the results are ANDed with zero masks. In parallel, four PRMT instructions build the low and high byte masks directly from the packed word.}
    \label{fig:FPMA-dequant-snc}
\end{figure}

Figure~\ref{fig:FPMA-dequant-snc} shows the runtime path. A 32-bit packed word contains eight FP4 weights. For the common case, the kernel separates the low and high 4-bit lanes, shifts each lane into the byte position of the FP8 encoding, and adds the prefolded scale byte. The optimization is to generate the zero mask before unpacking. A direct implementation would first expand the packed FP4 word into two 32-bit groups of 8-bit lanes and then test each expanded lane for the SNC zero marker. This doubles the amount of lane data that the integer pipeline must inspect. \PaperName{} instead applies \texttt{prmt} directly to the original packed word. The packed nibbles act as selectors into constant bytes, producing \texttt{0xff} for nonzero lanes and \texttt{0x00} for zero-marker lanes; two additional \texttt{prmt} operations arrange these bytes into the low and high masks that match the FPMA outputs. The final bitwise \texttt{AND} clears only zero-marker lanes, keeping true zeros exact without per-element branches and with a shorter mask-generation path.

For the subnormal payload $\pm0.5$, 198 pairs reach the bridge: 72 are exact, 118 differ by one ULP, and only eight exceed one ULP (2--4 ULP). All eight use the four smallest valid scale codes, \texttt{0x1C}--\texttt{0x1F}, where the result falls into the E4M3 subnormal range; their maximum absolute error is $2^{-7}=7.8125\times10^{-3}$ in the bridge's FP8 output domain, before the global scale is applied.

\subsection{WGMMA-Oriented Mainloop and Tiling}
\label{sec:wgmma-tiling}

\begin{figure}[t]
    \centering
    \includegraphics[width=\columnwidth]{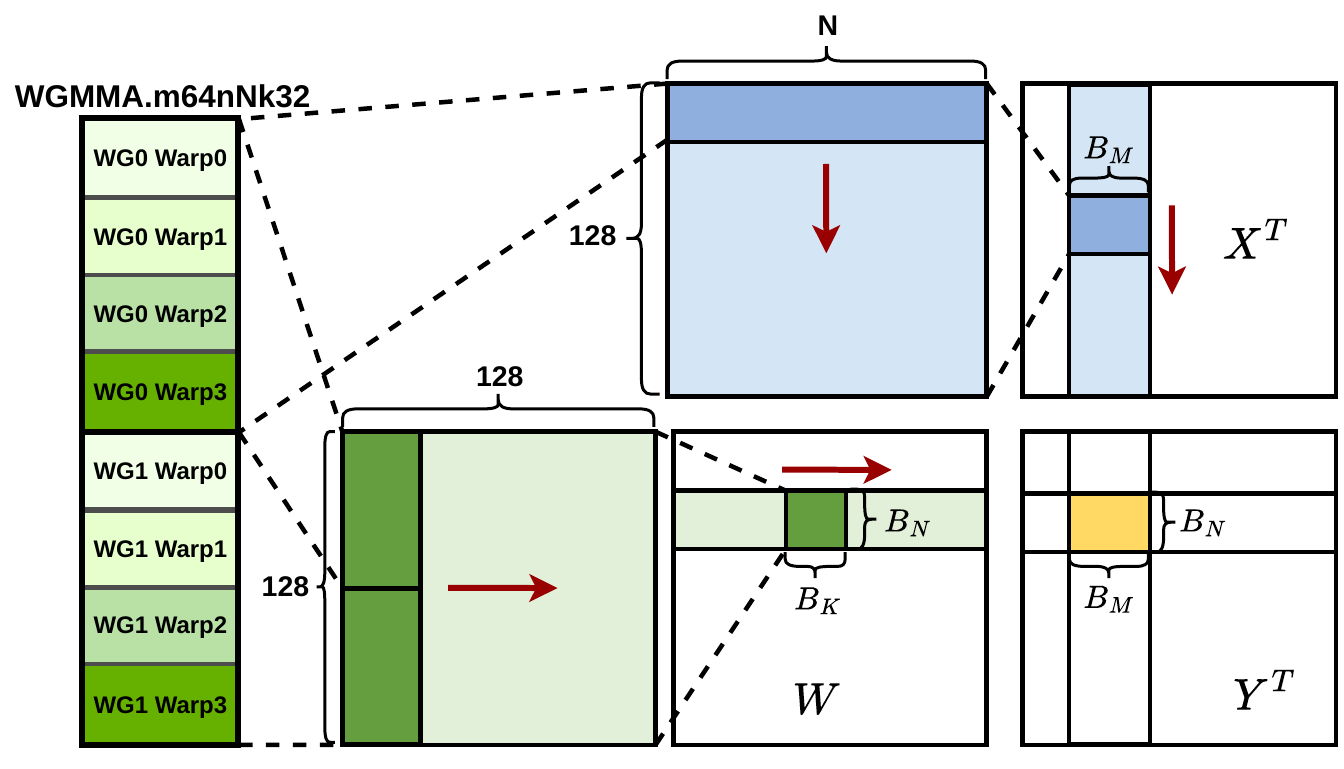}
    \caption{WGMMA-oriented operand mapping and tiling in \PaperName{}. Rewriting $Y=XW^T$ as $Y^T=WX^T$ places the dequantized weight tile on the register-capable WGMMA operand, maps the token dimension to the flexible WGMMA $n$ dimension, and decomposes each $B_K=128$ tile into \texttt{m64nNk32} sub-iterations.}
    \Description{Diagram of CTA tiling. Two warp groups of four warps each issue WGMMA m64nNk32 instructions. A 128 by 128 weight tile of W and an N-wide activation tile of X transposed advance along K, and their product forms a BN by BM output tile of Y transposed.}
    \label{fig:GEMM_loop_with_tiling}
\end{figure}

The FPMA bridge is only useful if its output can feed WGMMA without an expanded-weight round trip. This requirement determines the GEMM orientation before it determines the detailed pipeline. Hopper FP8 WGMMA instructions have fixed instruction shapes: the instruction $m$ dimension is 64, the instruction $k$ dimension is 32, and the instruction $n$ dimension can be selected from several hardware-supported sizes. More importantly for NVFP4A8, the WGMMA $A$ operand can be sourced from registers or shared memory, whereas the WGMMA $B$ operand is sourced from shared memory. Since FPMA constructs the dequantized weight fragment in registers, the weight fragment should be placed on the register-capable operand rather than written back to shared memory as an expanded FP8 tile.

Figure~\ref{fig:GEMM_loop_with_tiling} shows the resulting loop structure. For a logical GEMM $Y=XW^T$, where $X$ carries the token or batch dimension, the kernel evaluates the equivalent transposed product $Y^T=WX^T$ inside the CTA. This orientation maps the packed-and-dequantized weight tile $W$ to the WGMMA $A$ operand and maps the activation tile $X^T$ to the WGMMA $B$ operand. The transformation is an index-level choice inside the kernel rather than a separate transpose pass; the same logical output tile is stored with the corresponding index mapping.

This orientation also makes the tiling knobs align with serving workloads. We use uppercase $B_M$, $B_N$, and $B_K$ for tile sizes in the logical GEMM dimensions, and lowercase WGMMA $m$, $n$, and $k$ for the hardware instruction dimensions. In the shown configuration, a CTA covers a $B_M\times B_N$ logical output tile and advances through $K$ in $B_K=128$ chunks. Each chunk is decomposed into four \texttt{m64nNk32} WGMMA sub-iterations, while the two consumer warp groups cover the two 64-row halves of a $B_N=128$ weight/output-channel tile. The flexible WGMMA $n$ dimension is therefore the natural place to absorb different token counts, so $B_M$ becomes the main workload-dependent tile knob used later by the backend selector, and the numerical bridge stays the same for every token count.

\subsection{Overlap Pipeline}
\label{sec:overlap-pipeline}

With the WGMMA operand mapping fixed, the remaining question is whether the FPMA bridge is hidden or exposed in the steady state. \PaperName{} hides it with two levels of overlap that target different costs. The first level is the producer-consumer warp specialization of high-performance GEMM libraries such as CUTLASS, which overlaps global-to-shared-memory transfers with computation. This level alone leaves a serial chain inside each consumer: load a fragment from shared memory into registers (S2R), convert it with FPMA, then issue WGMMA. NVFP4A8 lengthens this chain, because every 16 weights need their own scale and every lane needs zero-marker masking. The second level, an issue-first consumer schedule, overlaps this chain with asynchronous WGMMA execution.

\begin{figure}[t]
    \centering
    \includegraphics[width=\columnwidth]{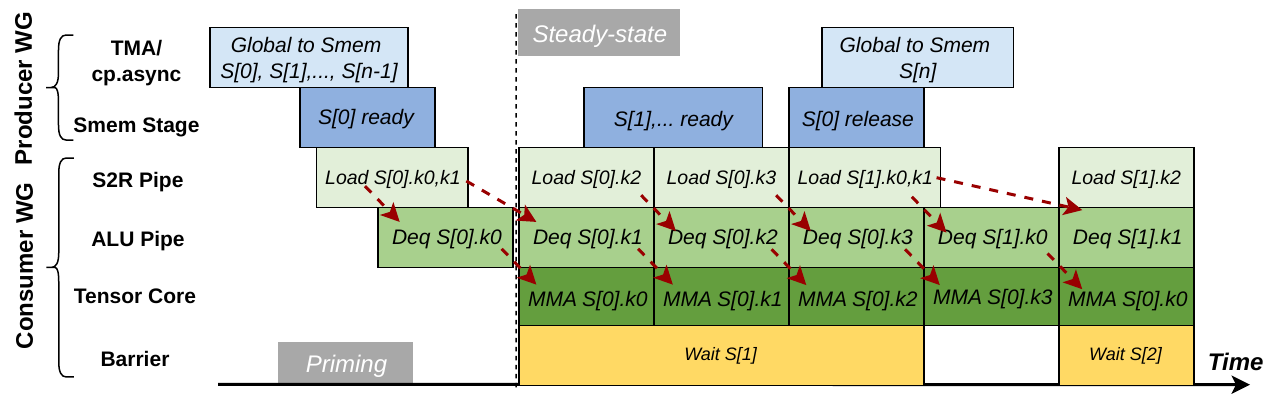}
    \caption{Fine-grained overlap pipeline. Producer warp groups prefetch activation, packed-weight, and scale tiles into shared memory, while consumer warp groups interleave WGMMA issue with future S2R and FPMA dequantization work.}
    \Description{Timeline with rows for the producer warp group (TMA copies from global to shared memory and shared-memory stage status) and the consumer warp group (S2R loads, ALU dequantization, Tensor Core MMA, and barrier waits). After a priming phase, the steady state overlaps loading a later k-slice, dequantizing the next k-slice, and running MMA on the current k-slice.}
    \label{fig:overlap-pipeline}
\end{figure}

\textbf{Level 1: producer-consumer transport.}
Each CTA has one producer warp group and two consumer warp groups, connected by a multi-stage shared-memory buffer. The producer issues TMA transfers for activation, packed-weight, and scale tiles; the consumers load, convert, and multiply. The per-stage footprint of a tile shape determines how many stages fit in shared memory, so \PaperName{} autotunes the tile shape together with the stage count: deeper staging hides more global-memory latency, while larger tiles improve Tensor Core efficiency and amortize metadata movement.

\textbf{Level 2: issue-first consumer schedule.}
A naive consumer converts each fragment right after loading it and issues WGMMA only when the conversion finishes, so the CUDA-core bridge sits directly in front of every Tensor Core issue. For compute-bound shapes, \PaperName{} instead staggers the three activities across $K$ slices. While the WGMMA of slice $k$ executes asynchronously, the consumer converts the already-loaded fragment of slice $k{+}1$ and loads the fragment of slice $k{+}2$ from shared memory, so up to three WGMMA groups stay in flight. S2R latency and the FPMA instructions thus fall inside the Tensor Core window, and the optimization target becomes the spacing between useful WGMMA issues rather than the standalone instruction count of the dequantizer. The fixed $B_K=128$ makes this schedule regular: each stage holds four \texttt{m64nNk32} sub-iterations, which leave enough slack to place S2R and FPMA work between WGMMA issue and wait points.

This second level is what \PaperName{} adds beyond conventional warp specialization, and it intentionally avoids a dedicated dequantization warp group that writes expanded fragments back to shared memory. Such a group would add a shared-memory round trip, extra synchronization with the MMA consumers, and a third warp role to balance. Because the bridge is lane-local and short, embedding it in the consumers keeps expanded weights register-resident.

\subsection{Dual-MMA Preinterleaved Weight Layout}
\label{sec:preint-layout}

The schedule above determines \emph{when} packed fragments move and convert; the remaining question is \emph{in what order} they are stored, because every reordering the layout does not provide must be reconstructed with integer instructions inside the mainloop. \PaperName{} therefore arranges the packed NVFP4 layout offline to match the register-resident pipeline. Similar to the Dual-MMA layout idea in LiquidGEMM~\cite{hu2025liquidgemm}, the dual-MMA preinterleaved layout permutes E2M1 elements at checkpoint-preparation time so that the lane order produced by a wide shared-memory read already matches the lane order WGMMA expects under the operand mapping of Section~\ref{sec:wgmma-tiling}.

The permutation serves two purposes. First, the low and high 4-bit lanes of every packed word are placed in the byte positions consumed by the FPMA add, so the bridge operates directly on the loaded word; an unpermuted layout would instead require per-word nibble shuffles in the mainloop to reassemble fragment order. Second, the fragments of two consecutive $k{=}32$ sub-iterations are stored contiguously per thread, so a single 128-bit shared-memory read feeds two WGMMA issues. This dual-MMA pair load halves the S2R instruction count and removes per-iteration address arithmetic from the steady state. The corresponding group-scale bytes are transported with the packed weight tile in the same order, and the FPMA result is already in the layout consumed by WGMMA. Expanded FP8 weights therefore never round-trip through shared memory; they exist only in registers between S2R, FPMA repair, and WGMMA issue. Like the prefolding and SNC recoding of Section~\ref{sec:fpma-bridge}, the permutation is a one-pass reordering of packed words and scale bytes: it preserves the compact 4.5-bit-per-weight storage and adds no runtime cost.

\subsection{Workload-Aware Backend}
\label{sec:kernel-design}

The tiling and overlap schedule above define how one CTA computes an NVFP4A8 output tile. Serving workloads still require a second decision: how many CTAs should cover the output space, and whether the reduction dimension should be split to recover occupancy. Decode and small-token MoE expert GEMMs often expose only a small number of output tiles, making them memory- or latency-bound. Prefill and large FFN GEMMs expose many output tiles and are closer to compute-bound execution. \PaperName{} therefore uses the same packed transport layer and mainloop, but selects between two backend families with a lightweight runtime predictor.

\subsubsection{Backend Schedule Selection}

\begin{figure*}[t]
    \centering
    \begin{subfigure}[t]{0.23\textwidth}
        \centering
        \includegraphics[width=\linewidth]{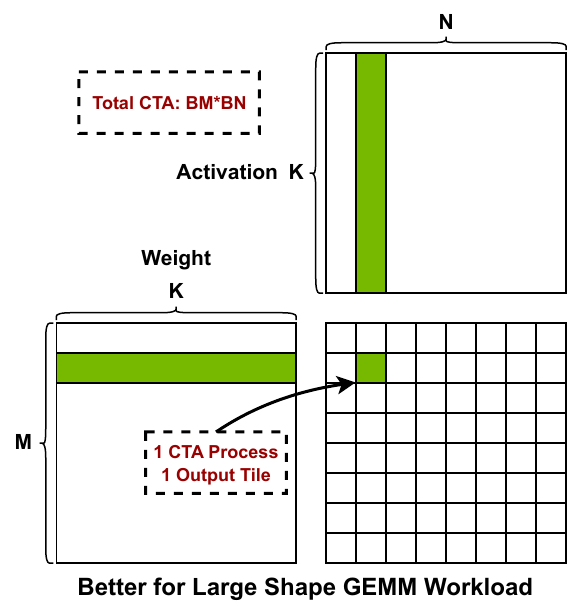}
        \caption{Full waves.}
        \label{fig:schedule-large-shape}
    \end{subfigure}
    \hfill
    \begin{subfigure}[t]{0.22\textwidth}
        \centering
        \includegraphics[width=\linewidth]{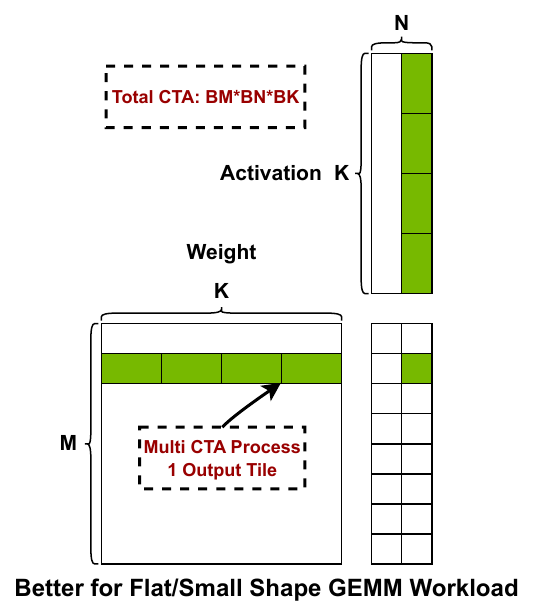}
        \caption{Tiles $<$ SMs.}
        \label{fig:schedule-small-shape}
    \end{subfigure}
    \hfill
    \begin{subfigure}[t]{0.54\textwidth}
        \centering
        \includegraphics[width=\linewidth]{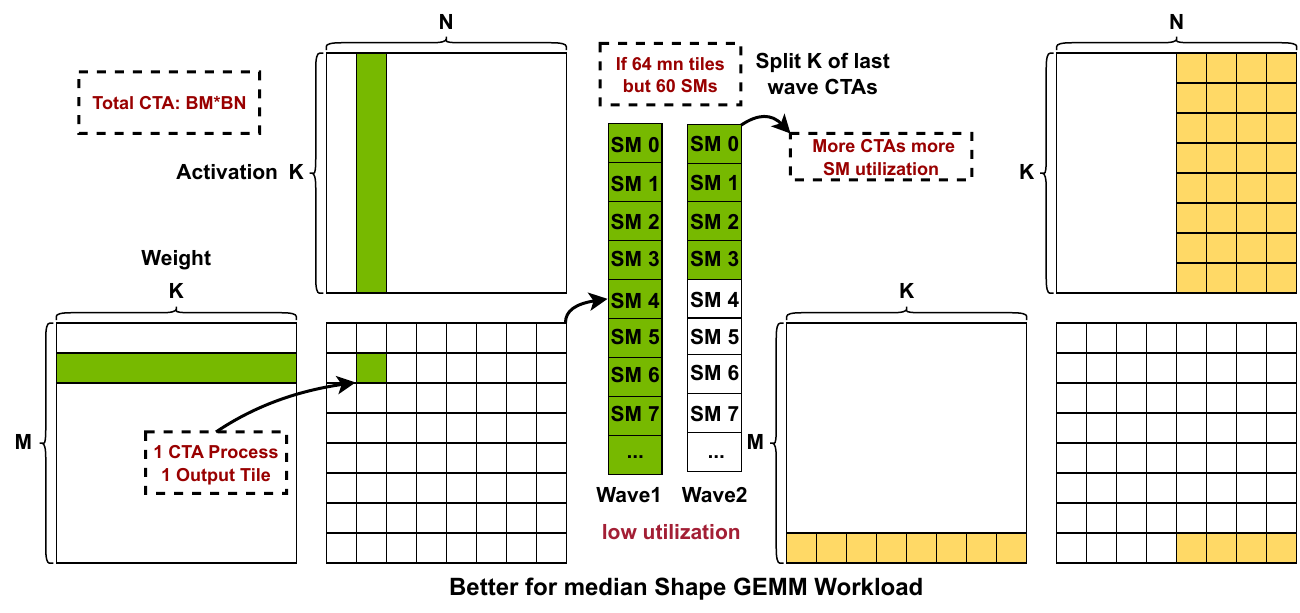}
        \caption{Partial last wave.}
        \label{fig:schedule-median-shape}
    \end{subfigure}
    \caption{Workload-aware backend schedules, determined by the number of output tiles relative to the number of SMs. The selector keeps the same NVFP4A8 mainloop, but changes whether output tiles are assigned data-parallel CTAs or split along $K$ to recover occupancy.}
    \Description{Three diagrams of weight, activation, and output tiles. When output tiles fill whole waves, one CTA computes one output tile. When there are fewer output tiles than SMs, several CTAs split K to compute one output tile. When the last wave is partial, for example 64 output tiles on 60 SMs leave the second wave mostly idle, the CTAs of the last wave split K to use more SMs.}
    \label{fig:workload-aware-backend-schedules}
\end{figure*}

For large-batch or many-token regimes, the backend uses data-parallel tiling: each CTA owns one logical output tile and iterates through the $K$ dimension locally. This schedule avoids inter-CTA reductions and is preferable when the $M\times N$ output-tile space already provides enough CTAs to fill the GPU.

For small-batch, few-token, or very large-$K$ regimes, the $M\times N$ tile space may be smaller than the number of SMs. The result is wave quantization: CTAs are launched in waves, but the last or only wave leaves many SMs idle. \PaperName{} uses a Stream-K backend in this case. Stream-K splits the $K$ dimension of an output tile across multiple CTAs, increasing parallelism when the output-tile space is too small. This is analogous to split-KV in flash decoding, where small batch size times the number of KV heads may be far below the SM count and additional parallelism must be extracted along the sequence dimension.

Choosing between the two backends trades two costs: keeping data-parallel tiling wastes the SM time left idle by a partially filled last wave, while splitting $K$ fills those SMs but adds partial sums that must be stored and reduced. The runtime predictor estimates both from tile counts. It first selects the tile height $B_M$ from the input matrix shape and token count, and fixes $B_N=B_K=128$ to match the mainloop of Section~\ref{sec:wgmma-tiling}. Let $S=q\cdot S_{\mathrm{SM}}$ be the effective number of CTA slots; in our current tiling mode, $q=1$, so $S=132$ on H100. For a shape $(M,N,K)$ and the selected $B_M$, the predictor computes
\begin{equation}
\begin{gathered}
m_b=\left\lceil M/B_M\right\rceil,\quad
n_b=\left\lceil N/B_N\right\rceil,\quad
k_b=\left\lceil K/B_K\right\rceil,\\
mn_{\mathrm{tiles}}=m_b n_b,\quad
w=\left\lceil mn_{\mathrm{tiles}}/S\right\rceil,\quad
f=mn_{\mathrm{tiles}}/(wS).
\end{gathered}
\end{equation}
Here $w$ is the number of data-parallel waves and $f$ is their average fill ratio, so $1-f$ is the fraction of SM time left idle. The tail tile count $t$, the number of tiles in the last wave, is $mn_{\mathrm{tiles}}$ if the problem fits in one partial wave and $mn_{\mathrm{tiles}}\bmod S$ otherwise. The predictor keeps data-parallel execution if $t=0$ or $f\ge0.85$, and selects Stream-K if $f\le0.75$. In between, it weighs the reduction cost: spreading the $tk_b$ tail $K$-iterations over $S$ CTAs gives $I_{\mathrm{cta}}=\lceil tk_b/S\rceil$ iterations per CTA, so each tail tile is split $r=\lceil k_b/I_{\mathrm{cta}}\rceil$ ways and produces $r-1$ extra partial results. Stream-K is selected only if the total reduction footprint $E_{\mathrm{red}}=t\max(r-1,0)B_MB_N$ is at most a constant budget $R_{\max}$.
In Figure~\ref{fig:schedule-median-shape} (60 SMs for illustration), 64 output tiles leave only $t=4$ tiles in the second wave, so $f=64/120\approx0.53$; Stream-K splits the $K$ loops of these four tiles across the idle SMs.

The thresholds and $R_{\max}$ are empirical constants calibrated on a small set of representative shapes; they keep the predictor cheap enough for runtime use but are not claimed to be globally optimal, and deployments can retune them. Orthogonal techniques such as persistent kernels are applied after this backend choice and are not counted as NVFP4A8 mechanisms.

\subsection{Serving Engine Integration}

To support end-to-end performance evaluation, we integrate \PaperName{} into vLLM, a widely used LLM serving framework. The integration exposes the fused NVFP4A8 kernel as a drop-in GEMM backend for packed NVFP4 weights and FP8 activations, while leaving higher-level serving policies such as batching and request scheduling outside the kernel. This separation lets the evaluation attribute serving-level gains to the kernel path described above rather than to unrelated changes in the serving engine.

\section{Evaluation}
\label{sec:evaluation}

We evaluate \PaperName{} along three axes.  First, we verify that the NVFP4A8 path preserves the quality advantage of fine-grained NVFP4 weights over coarse integer W4A8 baselines.  Second, we measure isolated GEMM performance to characterize the kernel-level benefit of the fused Hopper path.  Third, we integrate the kernel into an LLM serving stack and measure whether the kernel improvement translates to serving-level throughput and latency.

\subsection{Experimental Setup}

\PaperName{} is implemented in CUDA and PTX.  For serving experiments, we integrate the kernel into vLLM v0.20.2.  By default, \PaperName{} uses NVFP4 weight checkpoints and per-token FP8 activation quantization.  Unless otherwise stated, all measurements in our setup run on one node with 8$\times$H100 GPUs, PyTorch 2.11.0, and CUDA 12.8.  We use vLLM v0.20.2 (commit bc150f5) for serving experiments and TensorRT-LLM v1.0.0 (commit ae8270) for TensorRT-LLM baselines.

The accuracy study separates reported prior-paper baselines from configurations measured in our setup.  For cross-paper context, we include published Llama-model quantization baselines \cite{xiao2023smoothquant,frantar2022gptq,lin2024awq} and low-bit system baselines \cite{zhao2024atom,lin2025qserve,zhang2024qqq}.  For measured configurations, W4A8 (group size 128) and NVFP4A8 are quantized with GPTQ in \texttt{llmcompressor}~\cite{llmcompressor2024}, while NVFP4 and MXFP4 use round-to-nearest; all share the same 128 WikiText2 calibration sequences.  \PaperName{} uses an NVFP4 checkpoint from the same GPTQ flow. On Qwen3.6-35B-A3B, all experts and full-attention projections are quantized, while routers and linear-attention layers stay in BF16.  We report WikiText2 perplexity and mean zero-shot accuracy over ARC-Challenge, ARC-Easy~\cite{clark2018think}, WinoGrande~\cite{sakaguchi2021winogrande}, HellaSwag~\cite{zellers2019hellaswag}, and PIQA~\cite{bisk2020piqa}.

For kernel-level performance, we compare against cuBLAS BF16, cuBLAS FP8 with per-channel quantization, vLLM CUTLASS W4A8, QServe W4A8, TensorRT-LLM FP8, TensorRT-LLM W4A8, TensorRT-LLM W4A16, and NVFP4A16 Marlin in vLLM.
Beyond the BF16 high-precision reference, these baselines instantiate the three Hopper fallbacks of Section~\ref{sec:motivation}: the FP8 kernels stand in for offline FP8 conversion, the integer W4A8 kernels stand in for re-quantized W4A8 artifacts, and the W4A16 kernels represent the A16 fallback; among them, NVFP4A16 Marlin is the only baseline that consumes the NVFP4 checkpoint as stored.

For system-level performance, we compare against BF16 with cuBLAS BF16 GEMM, FP8 with vLLM CUTLASS FP8, W4A8 with vLLM CUTLASS W4A8, and NVFP4A16 with vLLM Marlin, mirroring the same fallback mapping within one serving stack.  We evaluate both offline and online serving.  All serving configurations use FP8 KV cache.  We keep vLLM's default H100 prefill chunk size: 16,384 tokens for offline serving and 8,192 tokens for online serving.  Comparable runs share the same hardware and serving stack.

\subsection{Accuracy}
\label{sec:Accuracy}

The accuracy experiments check whether the FPMA and SNC execution path preserves exact NVFP4A8 quality while improving over coarse integer W4A8.  WikiText2 perplexity captures language-modeling loss, while zero-shot accuracy tests whether the same numerical behavior carries over to downstream tasks.  Table~\ref{tab:ppl-prior-baselines} first places \PaperName{} against published Llama-only baselines; BF16, W4A8/GPTQ, and \PaperName{} are measured in our setup, while the remaining columns are taken from prior papers.

\begin{table}[t]
    \centering
    \caption{WikiText2 perplexity on Llama models. Groups indicate quantized formats and subcolumns identify methods. BF16, W4A8/GPTQ, and Ours are measured in our setup; other values are from prior work. Lower is better.}
    \label{tab:ppl-prior-baselines}
    \scriptsize
    \setlength{\tabcolsep}{3pt}
    \resizebox{\columnwidth}{!}{%
    \begin{tabular}{l c c cc c cccc}
    \toprule
    & BF16 & W8A8 & \multicolumn{2}{c}{W4A16} & W4A4 & \multicolumn{4}{c}{W4A8} \\
    \cmidrule(lr){2-2} \cmidrule(lr){3-3} \cmidrule(lr){4-5} \cmidrule(lr){6-6} \cmidrule(lr){7-10}
    Model & BF16 & SQ & GPTQ & AWQ & Atom & QoQ & QQQ & GPTQ & Ours \\
    \midrule
    Llama2-7B & 5.47 & 5.58 & 5.63 & 5.60 & 6.12 & 5.70 & 5.71 & 5.64 & 5.56 \\
    Llama3-8B & 6.14 & 6.25 & 6.56 & 6.54 & 7.76 & 6.76 & 6.64 & 6.66 & 6.42 \\
    \bottomrule
    \end{tabular}%
    }
\end{table}

Table~\ref{tab:w4a8-nvfp4a8-ppl-evaluation} removes cross-paper variation by using only configurations measured in our setup.  \PaperName{} stays within 0.07 perplexity of exact NVFP4A8 on every model, and below it on four of five, while improving over W4A8 by 0.06--0.24.  The Ours rows emulate the bridge's reconstructed weights bit-exactly; on the four dense models, running the \PaperName{} kernel in vLLM gives perplexity within 0.03 of these values.  Ours w/o SNC evaluates the same checkpoint without subnormal conversion and zero-marker masking; it raises perplexity on four of five models, by up to 0.41 on Qwen3-14B, confirming that SNC is needed to track the exact NVFP4A8 path.

\begin{table}[t]
    \centering
    \caption{WikiText2 perplexity for measured configurations across all evaluated models. Quantized rows use \texttt{llmcompressor} (GPTQ; round-to-nearest for NVFP4 and MXFP4). Lower is better.}
    \label{tab:w4a8-nvfp4a8-ppl-evaluation}
    \scriptsize
    \setlength{\tabcolsep}{2.0pt}
    \resizebox{\columnwidth}{!}{%
    \begin{tabular}{lccccc}
    \toprule
    Method & Llama2-7B & Llama3-8B & Qwen3-8B & Qwen3-14B & Qwen3.6-35B-A3B \\
    \midrule
    BF16 & 5.47 & 6.14 & 9.73 & 8.65 & 6.76 \\
    W4A8 & 5.64 & 6.66 & 9.92 & 8.87 & 6.89 \\
    NVFP4A16 & 5.56 & 6.41 & 9.85 & 8.77 & 6.81 \\
    NVFP4 & 5.78 & 9.74 & 10.06 & 8.91 & 7.04 \\
    MXFP4 & 6.15 & 7.74 & 10.90 & 9.95 & 7.24 \\
    NVFP4A8 (Exact) & 5.57 & 6.44 & 9.87 & 8.80 & 6.82 \\
    Ours w/o SNC & 5.64 & 6.64 & 9.78 & 9.20 & 6.88 \\
    Ours & 5.56 & 6.42 & 9.80 & 8.79 & 6.83 \\
    \bottomrule
    \end{tabular}%
    }
\end{table}

Table~\ref{tab:w4a8-nvfp4a8-acc-evaluation} reports the complementary task-level view.  Each number is the arithmetic mean over ARC-Challenge, ARC-Easy, WinoGrande, HellaSwag, and PIQA.  \PaperName{} reaches 71.98\% average accuracy, 0.28 points below BF16 and 0.28 points above exact NVFP4A8, showing FPMA dequantization has negligible task-level accuracy impact.  It also improves over W4A8 by 0.59 points, while w/o SNC loses 0.17 points on average, matching the perplexity trend.

\begin{table}[t]
    \centering
    \caption{Mean zero-shot accuracy over ARC-Challenge, ARC-Easy, WinoGrande, HellaSwag, and PIQA. Each entry averages the five task accuracies for one model; quantized rows use \texttt{llmcompressor} (GPTQ; round-to-nearest for NVFP4 and MXFP4). Higher is better.}
    \label{tab:w4a8-nvfp4a8-acc-evaluation}
    \scriptsize
    \setlength{\tabcolsep}{2.5pt}
    \resizebox{\columnwidth}{!}{%
    \begin{tabular}{lcccccc}
    \toprule
    Method & Llama2-7B & Llama3-8B & Qwen3-8B & Qwen3-14B & Qwen3.6-35B-A3B & Avg. \\
    \midrule
    BF16 & 68.62 & 72.80 & 71.56 & 74.97 & 73.34 & 72.26 \\
    W4A8 & 68.38 & 71.25 & 69.77 & 74.39 & 73.18 & 71.39 \\
    NVFP4A16 & 68.21 & 71.61 & 71.31 & 74.20 & 73.44 & 71.75 \\
    NVFP4A8 (Exact) & 68.39 & 71.63 & 71.19 & 74.37 & 72.90 & 71.70 \\
    NVFP4 & 67.59 & 70.67 & 70.86 & 72.91 & 72.58 & 70.92 \\
    MXFP4 & 66.20 & 69.38 & 67.09 & 72.15 & 73.31 & 69.63 \\
    Ours w/o SNC & 67.82 & 71.85 & 71.74 & 74.18 & 73.48 & 71.81 \\
    Ours & 68.29 & 71.90 & 71.68 & 74.40 & 73.62 & 71.98 \\
    \bottomrule
    \end{tabular}%
    }
\end{table}

\subsection{Kernel Performance}
\label{sec:kernel-performance}

\begin{figure*}[t]
    \centering
    \includegraphics[width=\textwidth]{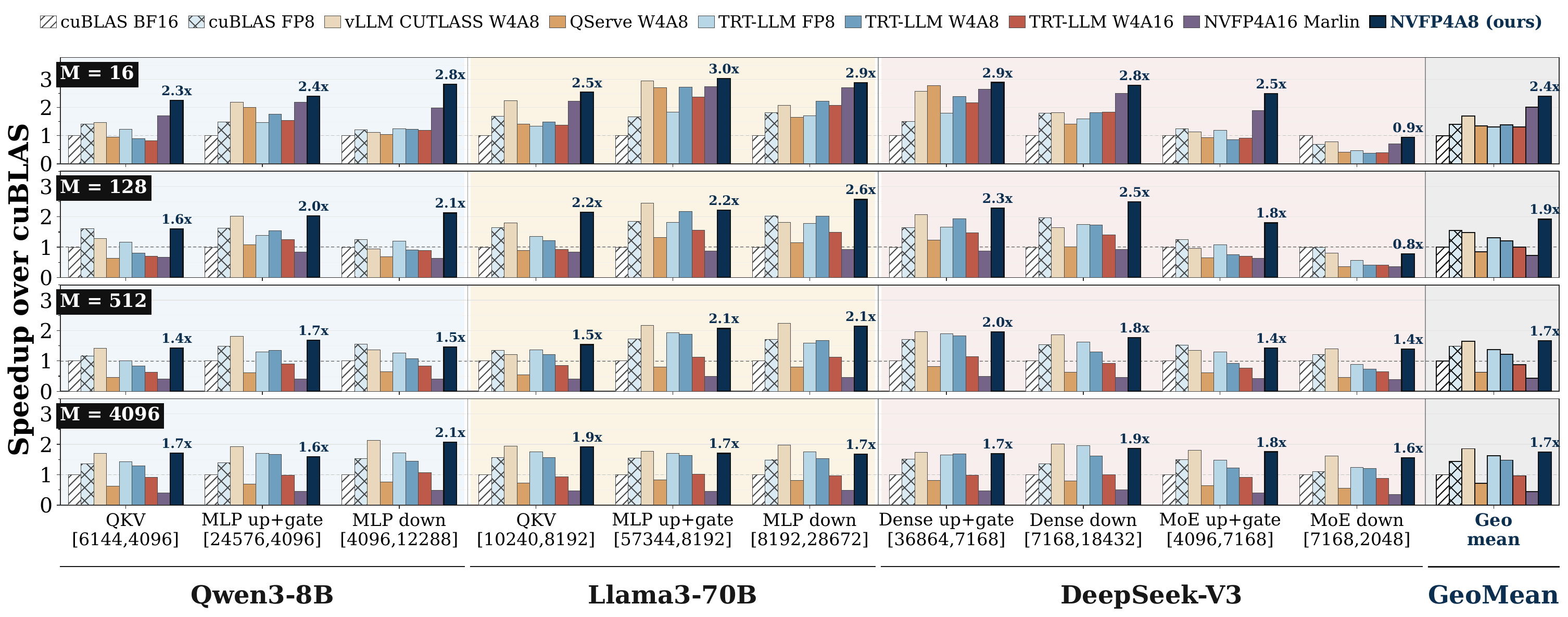}
    \caption{Kernel speedup over cuBLAS BF16 across model-derived GEMM shapes. Higher is better.}
    \Description{Grouped bar chart in four rows, for M of 16, 128, 512, and 4096, showing the speedup over cuBLAS BF16 of nine kernels on QKV, MLP, dense, and MoE GEMM shapes from Qwen3-8B, Llama3-70B, and DeepSeek-V3, plus a geometric mean. NVFP4A8 (ours) reaches geometric-mean speedups of 2.4x, 1.9x, 1.7x, and 1.7x in the four rows.}
    \label{fig:kernel-performance-speedup}
\end{figure*}

The kernel benchmark uses 10 model-derived GEMM shapes from Qwen3-8B, Llama3-70B, and DeepSeek-V3, covering QKV, gate/up, down-projection, dense FFN, and MoE FFN layers.  For each shape, we sweep $M \in \{16,128,512,4096\}$, yielding 40 configurations, and report median latency over repeated benchmark iterations.

Figure~\ref{fig:kernel-performance-speedup} reports speedup over cuBLAS BF16.  Across all shapes, \PaperName{} achieves geometric-mean speedups of 1.91$\times$ over cuBLAS BF16, 1.30$\times$ over cuBLAS FP8, 1.15$\times$ over vLLM CUTLASS W4A8, 2.26$\times$ over QServe W4A8, 1.37$\times$ over TensorRT-LLM FP8, 1.45$\times$ over TensorRT-LLM W4A8, 1.86$\times$ over TensorRT-LLM W4A16, and 2.62$\times$ over NVFP4A16 Marlin.  These results show that \PaperName{} realizes the intended NVFP4A8 tradeoff: weights retain the storage and bandwidth advantage of a 4-bit format, while activations and reconstructed fragments still reach the high-throughput 8-bit Tensor Core path.
In fallback terms, outperforming cuBLAS FP8 (1.30$\times$) while storing weights at 4.5 bits per element removes the storage motive for offline FP8 conversion, and the 2.62$\times$ gain over NVFP4A16 Marlin is the execution cost that the checkpoint-preserving A16 fallback would otherwise pay.

The per-shape trend matches the roofline prediction in Figure~\ref{fig:roofline-model}.  In memory- or latency-bound regimes, including small-$M$ and narrow MoE shapes, compact NVFP4 weight and scale movement reduces bandwidth pressure.  In compute-bound regimes, including large-$M$ projection and FFN shapes, the overlap schedule hides most FPMA and shared-memory-to-register work, so the kernel remains close to the FP8 Tensor Core path instead of becoming conversion-bound.

\subsection{Serving Performance}
\subsubsection{Offline Serving Performance}

Serving experiments evaluate whether the kernel-level gains translate through the vLLM execution path.  We measure offline fixed-length generation in vLLM with 1024 input tokens and 512 generated tokens.  Batch size is swept over 1, 4, 16, 64, and 256.  Llama-3.3-70B-Instruct uses tensor parallelism of 2.  We report output-token throughput.

\begin{figure}[t]
    \centering
    \includegraphics[width=\columnwidth]{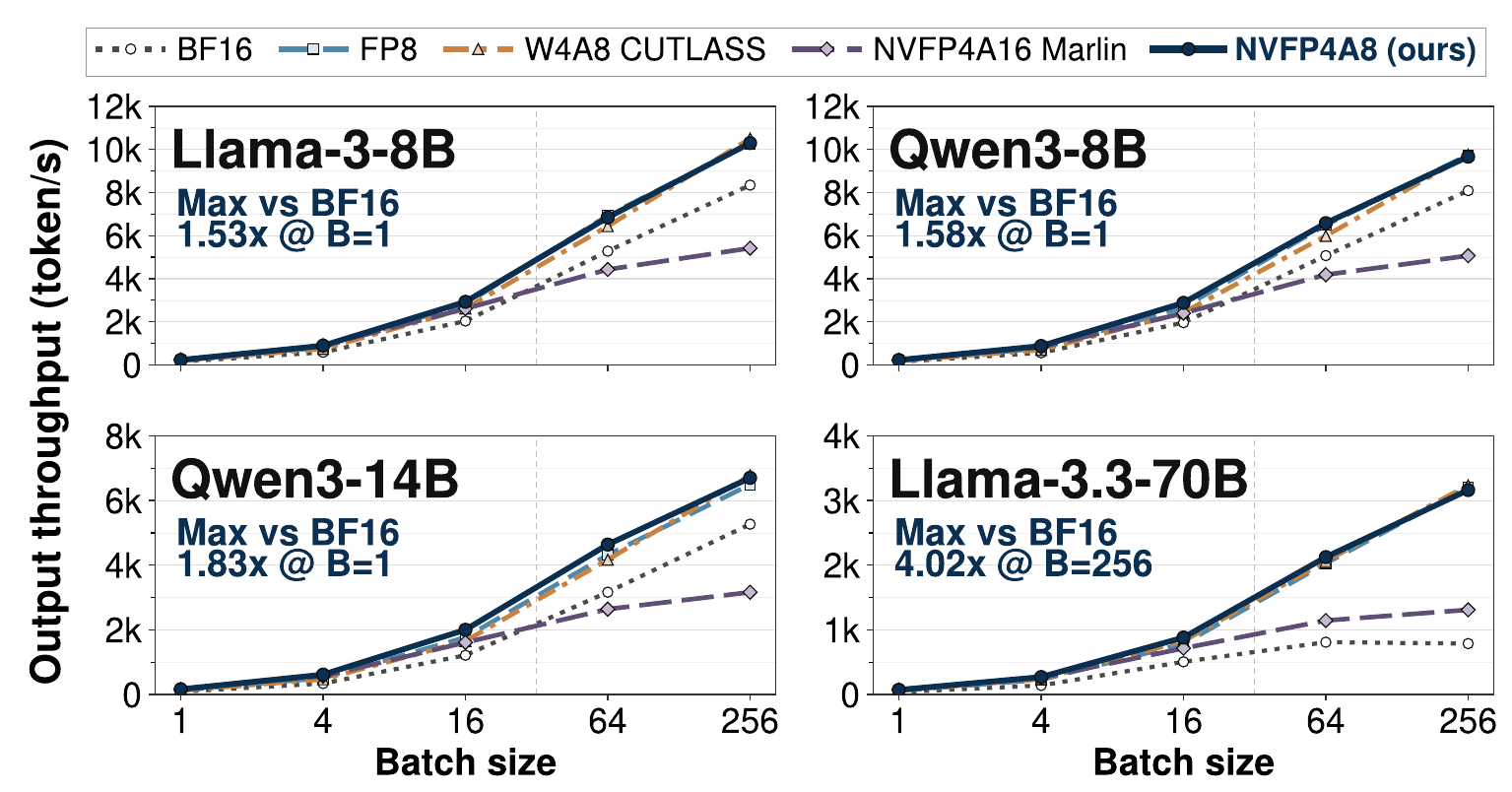}
    \caption{Offline fixed-length generation throughput in vLLM. Each run uses 1024 input tokens, 512 generated tokens, FP8 KV cache, and disabled prefix caching. Llama-3.3-70B-Instruct uses TP=2. Higher is better.}
    \Description{Four line charts, for Llama-3-8B, Qwen3-8B, Qwen3-14B, and Llama-3.3-70B, of output throughput in tokens per second versus batch size from 1 to 256, comparing BF16, FP8, W4A8 CUTLASS, NVFP4A16 Marlin, and NVFP4A8 (ours). Ours tracks or exceeds FP8 and W4A8, while Marlin flattens at large batches; the maximum speedups over BF16 are 1.53x, 1.58x, 1.83x, and 4.02x.}
    \label{fig:offline-serving-speedup}
\end{figure}

Figure~\ref{fig:offline-serving-speedup} shows that the isolated GEMM gains carry over to offline serving.  Across the four models and five batch points, \PaperName{} improves geometric-mean throughput by 1.64$\times$ over BF16, 1.09$\times$ over FP8, 1.13$\times$ over W4A8, and 1.35$\times$ over NVFP4A16 Marlin.
\PaperName{} thus serves the NVFP4 checkpoint as stored while delivering higher geometric-mean throughput than every fallback artifact.  The gains over BF16 increase with model size, from 1.40$\times$ on Llama3-8B to 2.33$\times$ on Llama-3.3-70B-Instruct, suggesting that compact NVFP4 execution becomes more valuable as memory pressure grows.

\PaperName{} is the strongest in latency-sensitive and moderate-batch regimes, where it outperforms both FP8 and W4A8 on every model.  At batch size 256, W4A8 is marginally higher, but \PaperName{} remains within 0.98--0.99$\times$ of the best W4A8 point while retaining the NVFP4 accuracy advantage observed above.  Compared with NVFP4A16 Marlin, \PaperName{} improves high-batch throughput by 1.90$\times$--2.41$\times$, confirming that the A8 activation path is necessary to turn NVFP4 storage savings into serving-level throughput rather than only kernel-level speedup.

\subsubsection{Online Serving Performance}

Online serving experiments replay ShareGPT trace, sweeping the offered request rate for four models and reporting sustained request throughput.

\begin{figure}[t]
    \centering
    \includegraphics[width=\columnwidth]{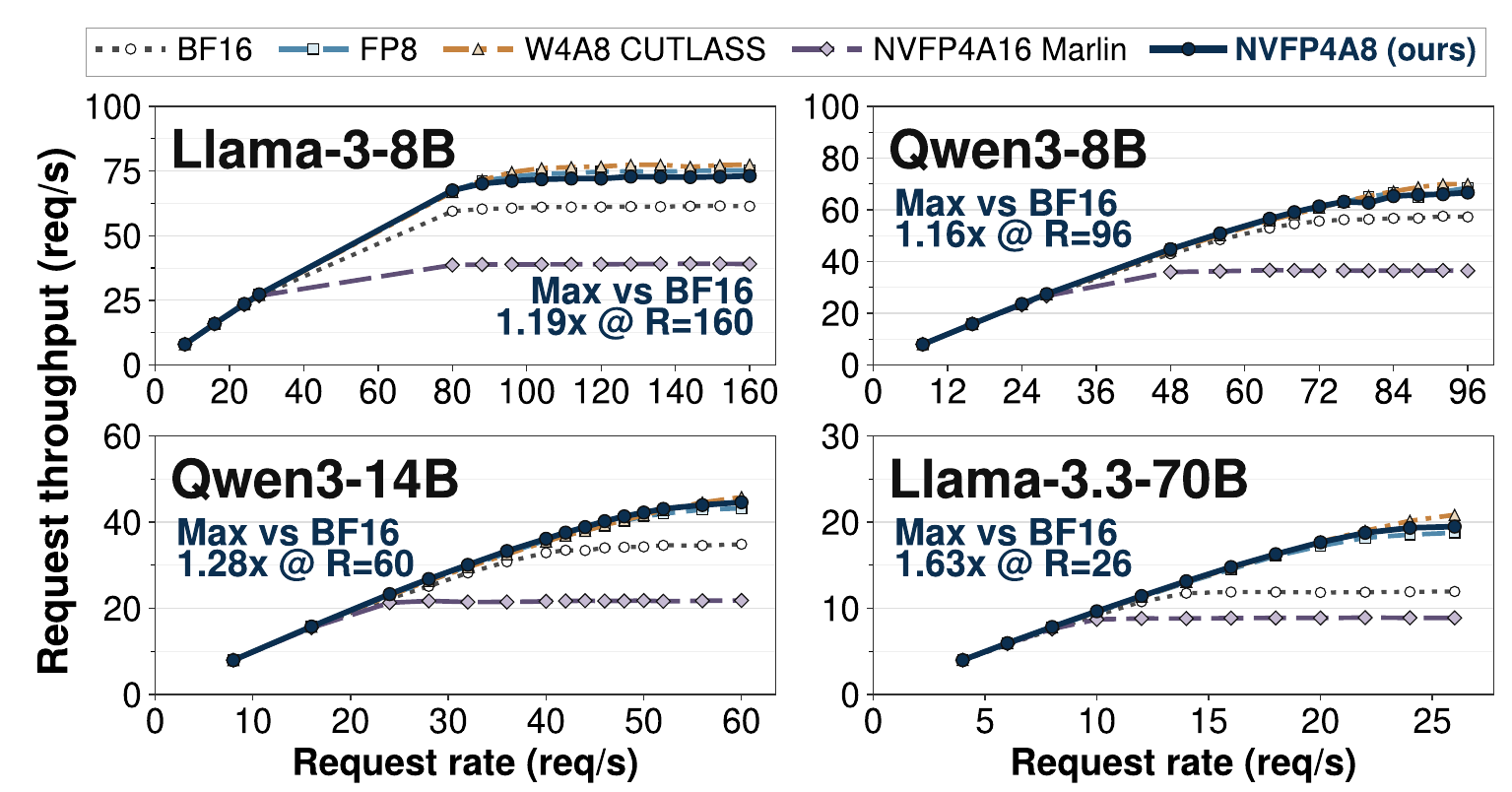}
    \caption{Online serving throughput compared with vLLM baselines. The dataset is ShareGPT.}
    \Description{Four line charts of request throughput versus request rate for the same four models and baselines. All methods follow the offered rate until they saturate; ours saturates close to FP8 and W4A8 and well above BF16 and NVFP4A16 Marlin, with maximum speedups over BF16 of 1.19x, 1.16x, 1.28x, and 1.63x.}
    \label{fig:online-serving-throughput}
\end{figure}

Figure~\ref{fig:online-serving-throughput} confirms that the offline gains carry over to online serving.  \PaperName{} saturates at 73.1, 66.7, 44.6, and 19.5 requests/s on the four models. Its peak throughput is 1.16$\times$--1.63$\times$ that of BF16 and 1.82$\times$--2.18$\times$ that of NVFP4A16 Marlin. It stays within 2.6--6.5\% of W4A8 and exceeds FP8 by 3.2\% on Qwen3-14B and 3.8\% on Llama-3.3-70B-Instruct.  Before saturation, \PaperName{} delivers the highest throughput of all methods at the same offered rate. It exceeds both FP8 and W4A8 over 48--76 requests/s on Qwen3-8B, 32--52 on Qwen3-14B, and 10--18 on Llama-3.3-70B-Instruct. At low load, it also has the lowest p90 TPOT on every model, e.g., 20.4\,ms on the 70B model versus 22.4\,ms for W4A8.  NVFP4A16 Marlin instead exceeds 100\,ms p90 TPOT already at 28 requests/s on Qwen3-14B, failing latency targets long before its throughput ceiling.

\subsection{Ablation and Profiling}
\label{sec:ablation-profiling}

\begin{figure}[t]
    \centering
    \includegraphics[width=\columnwidth]{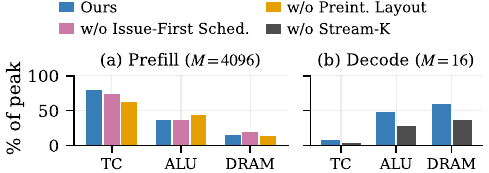}
    \caption{Pipe utilization for one representative GEMM per serving regime: (a) compute-bound prefill $(4096,24576,4096)$ and (b) latency-bound decode $(16,8192,28672)$.}
    \Description{Two grouped bar charts of Tensor Core, ALU, and DRAM utilization as a percentage of peak. For prefill with M of 4096, the full kernel is compared with variants without the issue-first schedule and without the preinterleaved layout. For decode with M of 16, it is compared with a variant without Stream-K, which has lower ALU and DRAM utilization.}
    \label{fig:ablation-profiling}
\end{figure}

Figure~\ref{fig:ablation-profiling} profiles one representative shape per regime, ablating the dual-MMA preinterleaved layout, the issue-first schedule, and the Stream-K backend on their target workloads.  On the prefill shape, the full kernel keeps the bridge hidden, sustaining 78.8\% Tensor Core activity alongside a 36.8\%-active ALU stream; reverting the issue-first schedule drops Tensor Core activity to 74.4\%, and removing the preinterleaved layout collapses it to 61.7\% with ALU activity at 44.0\%. This is the conversion-bound failure mode that the layout prevents.  The decode shape is latency-bound (7.1\% Tensor Core activity): data-parallel tiling covers the 132 SMs with only 64 output tiles, so DRAM utilization falls from 58.8\% to 36.5\% (vLLM CUTLASS W4A8 reaches 39.7\% on the same shape).

\subsection{Discussion: Beyond Hopper}
\label{sec:discussion}

Three principles of \PaperName{} are independent of the Hopper ISA: (1) bridge a non-native weight format in the register fragment that feeds the MMA, not in a converted checkpoint or an expanded-weight buffer; (2) when the payload and the block scale are both floating-point codes, use FPMA to turn per-element scaling into an integer add on the codes; and (3) move format repairs such as range prefolding, subnormal conversion, and zero markers into one-pass offline rewrites. The Hopper-specific parts are the $Y^T=WX^T$ operand mapping, the warp-specialized pipeline and preinterleaved layout tuned to WGMMA, and predictor thresholds calibrated for the 132 SMs of H100; porting to other FP8-capable GPUs would re-derive only these.

\section{Conclusion}
This paper presented \PaperName{}, a Hopper-compatible NVFP4A8 execution path for native NVFP4 checkpoints. \PaperName{} closes the storage-execution gap between NVFP4 checkpoint storage and Hopper's FP8-class WGMMA interface by constructing FP8-compatible operands directly in registers.
The key mechanism is an encoded-domain FPMA bridge that maps E2M1-by-E4M3 scaling to CUDA-core integer shift-and-add operations. Offline recoding lets the bridge serve the unchanged checkpoint, and a WGMMA-oriented mainloop keeps the bridge off the Tensor Core critical path.
Evaluation shows that \PaperName{} stays within 0.07 perplexity of exact NVFP4A8 and reaches 71.98\% average zero-shot accuracy, 0.59 points above W4A8. It achieves a 1.15$\times$ geometric-mean kernel speedup over vLLM CUTLASS W4A8 and improves vLLM offline serving throughput by 1.13$\times$ over W4A8. \PaperName{} thus enables forward-compatible NVFP4 serving on pre-Blackwell Hopper GPUs without fragmenting checkpoint distribution.
\bibliographystyle{ACM-Reference-Format}
\bibliography{refs_v3}

\end{document}